\documentclass[11pt,a4paper]{article}
\usepackage{jheppub}
\usepackage[T1]{fontenc}
\usepackage{amsmath,amssymb}
\graphicspath{{Figure/}{./}}

\title{The entropy of a toric diagram}
\author[a]{Antonio Amariti}
\author[b]{and Alessandro Nato}
\affiliation[a]{INFN, Sezione di Milano, Via Celoria 16, I-20133 Milano, Italy}
\affiliation[b]{Dipartimento di Fisica, Universit\`a degli Studi di Milano, Via Celoria 16, I-20133 Milano, Italy}
\emailAdd{antonio.amariti@mi.infn.it}
\emailAdd{alessandro.nato@studenti.unimi.it}

\abstract{The entropy of supersymmetric rotating AdS$_5$ black holes can be studied through the Legendre transform of an entropy function written in terms of the chemical potentials conjugate to the conserved charges. Supersymmetry imposes a linear constraint on these chemical potentials, and the entropy is proportional to the corresponding Lagrange multiplier. The problem then amounts to finding an equation relating this multiplier to the conserved charges. While toric quiver gauge theories provide a large class of examples of the AdS$_5$/CFT$_4$ correspondence, such an equation is known only in a few of these cases. Here we show how to obtain this equation for generic independent charges and derive an explicit formula for its degree in terms of the geometry of the toric diagram. We also show that the equation is cubic if and only if the cubic coefficients of the associated very special geometry satisfy the algebraic condition for symmetric spaces, and classify the toric diagrams satisfying this condition. Finally, by expanding around the universal black hole, we express the corrections to the square of the entropy and to the nonlinear constraint among the charges, at quadratic order in the mesonic and baryonic charges, in terms of the two-point functions of the conserved currents, which can be computed from the toric diagram.}

\begin{document}
\maketitle
\flushbottom

\section{Introduction}
\label{sec:introduction}

Obtaining the entropy $\mathcal S$ of a supersymmetric rotating black hole in asymptotically AdS$_5$ spacetime \cite{Gutowski:2004ez,Gutowski:2004yv,Chong:2005da,Chong:2005hr,Kunduri:2006ek} through the AdS/CFT correspondence has been a fertile field of research in recent years. Supersymmetric localization provides a powerful tool for this purpose: the entropy can be extracted from the Witten index on a three-sphere, known as the superconformal index (SCI) \cite{Romelsberger:2005eg,Kinney:2005ej}. Extracting the entropy from the index has, however, proved nontrivial because of the cancellations between bosonic and fermionic states induced by $(-1)^F$. Indeed, it took more than a decade to find a way to overcome this difficulty.

A remarkable result that boosted research in this direction was the proposal in \cite{Hosseini:2017mds}, where the authors introduced a function $S_E$, denoted the \emph{Entropy Function}, that can be used to extract the entropy through a Legendre transform. In that paper, the authors matched the results of \cite{Gutowski:2004yv,Kunduri:2006ek} for AdS$_5$ black holes in $\mathrm{U}(1)^3$ gauged supergravity. Their entropy function was then obtained directly from the SCI in \cite{Choi:2018hmj,Honda:2019cio,ArabiArdehali:2019tdm} by taking a so-called Cardy-like limit, and independently in \cite{Benini:2018ywd} using the Bethe Ansatz formulation of the SCI \cite{Benini:2018mlo} for equal angular chemical potentials. The Cardy limit of the SCI for four-dimensional $\mathcal N=1$ theories, originally studied in \cite{DiPietro:2014bca}, has been further investigated in \cite{Kim:2019yrz,Cabo-Bizet:2019osg,GonzalezLezcano:2020yeb,Amariti:2021ubd,Cassani:2021fyv,Ardehali:2021irq}. Both approaches were subsequently extended to toric quiver gauge theories, reproducing the same entropy function at leading order in $N$ in suitable regions of the space of chemical potentials \cite{Amariti:2019mgp,GonzalezLezcano:2019nca,Lanir:2019abx,Cabo-Bizet:2020nkr,Benini:2020gjh}. The entropy function has also been recovered by exploiting the modular properties of the SCI \cite{Goldstein:2020yvj,Jejjala:2021hlt,ArabiArdehali:2021nsx}. Further developments of the Bethe Ansatz approach include the study of unequal angular chemical potentials \cite{Aharony:2024ntg} and of the structure of the solutions to the Bethe Ansatz equations \cite{Benini:2021ano,Amariti:2025vjd,Eghrari:2026hhq,DeMarco:2026wud}. The relation between the Bethe Ansatz and Cardy-like approaches has recently been extended to non-toric quiver gauge theories \cite{arXiv:2612.35637}. The entropy function has also been obtained from the giant graviton expansion \cite{Imamura:2021ytr,Gaiotto:2021xce,Beccaria:2023hip,Chen:2024erz}.

Extracting $\mathcal S$ from $S_E$ through a Legendre transform is, however, less straightforward than one might imagine. This entropy function has a rigid structure: its numerator is determined by the cubic polynomial defining the very special real geometry of five-dimensional supergravity, whose coefficients also determine the Chern--Simons couplings. This structure can also be obtained through equivariant localization of the supersymmetric on-shell action \cite{Colombo:2025ihp,BenettiGenolini:2025icr,Colombo:2025yqy,Cassani:2026teb,BenettiGenolini:2026cdw}. In the dual field theory, this cubic is evaluated in the chemical potentials conjugated to the electric charges and encodes the 't Hooft anomalies, which can be extracted from the toric diagram for toric quiver gauge theories \cite{Butti:2005vn,Benvenuti:2006xg,Amariti:2019mgp}, while the denominator is the product of the chemical potentials conjugated to the angular momenta.

In addition, supersymmetry imposes a constraint on the chemical potentials, which can be enforced through a Lagrange multiplier $\Lambda$. Determining this multiplier is equivalent to determining the entropy \cite{Hosseini:2017mds,Cabo-Bizet:2018ehj,Choi:2018hmj,Benini:2018ywd}. In the $\mathrm{U}(1)^3$ case, requiring a real entropy reproduces the nonlinear constraint among the charges of the regular supersymmetric black-hole solution.

Beyond the STU case, $\mathcal S$ can also be extracted in a similar way when the sections of the very special geometry of the corresponding five-dimensional gauged supergravity parametrize a symmetric space \cite{Kunduri:2006ek,Cassani:2019mms}. This condition is not satisfied in general, and for toric quiver gauge theories the Legendre transform has been computed only in a few cases corresponding to $\mathcal N=2$ and $\mathcal N=1$ orbifolds of $S^5$ \cite{Amariti:2019mgp}.\footnote{The very special geometries associated with these examples also describe symmetric spaces, as we discuss below.}

One may wonder whether this is merely a technical difficulty or whether there are deeper reasons. For example, it is not clear whether the entropy obtained through this prescription is generally real or whether one should take the real part of a complex result, in which case it is also unclear whether any constraint on the charges should be imposed \cite{Agarwal:2020zwm,Cabo-Bizet:2023ejm}. Furthermore, consistent truncations incorporating all the gauge fields dual to the global currents are not generally available for toric quiver gauge theories. For $T^{1,1}$, the consistent truncation \cite{Cassani:2010na,Bena:2010pr,Halmagyi:2011yd} used in \cite{Benini:2020gjh} includes the gauge fields dual to the R and baryonic currents, but not those dual to the mesonic flavor currents.

In the following, we consider the entropy function for toric quiver gauge theories and look for a real entropy from its Legendre transform, corresponding to a purely imaginary $\Lambda$. At a technical level, $\Lambda$ is determined from the extremization equations for $S_E$ with respect to the chemical potentials conjugated to the electric charges and angular momenta. One expects exact relations of the form $\Phi(\Lambda,Q_I,J_{1,2})=0$, where $\Phi$ is cubic in $\Lambda$ for the cases associated with symmetric spaces. For general toric theories, such a cubic relation has not been found in the literature. Here we aim to fill this gap by finding exact relations of the form $\Phi(\Lambda,Q_I,J_{1,2})=0$ for the infinite family of $L^{p,q,r}$ quiver gauge theories. For generic members of this family, we find a polynomial of degree twelve. Restricting to $p=q=r=1$, corresponding to the conifold, the degree of this equation in $\Lambda$ reduces to nine.

For toric diagrams with more than four external vertices, we give a constructive procedure for obtaining the polynomial in $\Lambda$ and apply it to $dP_2$, where we find an equation of higher degree. The degree of the polynomial can actually be predicted directly from the geometry of the toric diagram. We obtain a general formula relating its degree to the geometry of the toric diagram and to the singularities of the curve defined by the numerator of the Sasakian volume function.

For the conifold, restricting to the R-charge and baryonic charge reduces the equation for $\Lambda$ to a quintic, from which we obtain an explicit expression for the entropy and a nonlinear constraint among the charges. For equal angular momenta, this quintic also follows from the gravitational attractor equations, using their equivalence to the extremization of the entropy function established in \cite{Benini:2020gjh}.

These relations determine $\Lambda$ algebraically, but extracting the entropy becomes increasingly difficult as their degree grows. We therefore return to the extremization equations for $S_E$ and study the expansion in non-R charges around the saddle associated with the universal black hole. The quadratic correction to $\mathcal S^2$ is determined by the two-point coefficients of the global currents, while the higher-order terms involve the cubic 't Hooft anomalies. When the sections of the very special geometry parametrize a symmetric space, the quadratic expression for $\mathcal S^2$ is exact. We also establish the converse: a cubic equation for $\Lambda$ requires the algebraic condition \eqref{eq:sugracondition} for symmetric very special geometry. This allows us to identify all the toric diagrams satisfying this condition: those with three vertices and all additional perimeter points on the same side. For general toric theories, we consider the real critical value of the constrained Legendre transform of $S_E$ on the branch that is connected to the universal saddle as a candidate for the black-hole entropy, wherever this branch admits a regular continuation.

The paper is organized as follows. In section \ref{sec:legendre} we review the entropy function and its Legendre transform. In section \ref{sec:lpqr} we determine the polynomial in $\Lambda$ for the $L^{p,q,r}$ family and discuss the conifold. In section \ref{sec:morevertices} we generalize the construction to toric diagrams with more than four external vertices by studying the case of $dP_2$. In section \ref{sec:expansion} we study the entropy and the constraint among the charges by expanding around the universal black hole. In section \ref{sec:toricdegree} we relate the degree of the polynomial to the toric diagram and classify the cases associated with symmetric spaces. We conclude in section \ref{sec:conclusions}.

\section{The entropy function and its Legendre transform}
\label{sec:legendre}
The entropy function for a toric quiver gauge theory with $d$ external points takes the form \cite{Amariti:2019mgp,GonzalezLezcano:2019nca,Lanir:2019abx,Cabo-Bizet:2020nkr,Chen:2024erz}
\begin{equation}\label{se}
 S_E=-\frac{i\pi N^2}{6\omega_1\omega_2}
 \sum_{I,J,K=1}^d C_{IJK}\Delta_I\Delta_J\Delta_K .
\end{equation}
The chemical potentials $\Delta_I$ are associated with these points and $\omega_{1,2}$ are conjugate to the angular momenta. Collinear points on the boundary of the toric diagram are included when the corresponding baryonic charges are considered. For lifted vertices $v_I=(1,w_I)$ the coefficients are
\begin{equation}\label{detC}
 C_{IJK}=|\det(v_I,v_J,v_K)| .
\end{equation}
We use the supersymmetry constraint
\begin{equation}\label{constraint}
 \sum_{I=1}^d\Delta_I-\omega_1-\omega_2=1 .
\end{equation}
The constrained Legendre transform is obtained by extremizing
\begin{equation}\label{leg}
 \mathcal S=S_E-2\pi i\left(\sum_{I=1}^d Q_I\Delta_I+\sum_{i=1}^2J_i\omega_i\right)
 -2\pi i\Lambda\left(\sum_{I=1}^d\Delta_I-\omega_1-\omega_2-1\right).
\end{equation}
The extremization equations for the chemical potentials give
\begin{equation}\label{station}
 \frac{\partial S_E}{\partial\Delta_I}=2\pi i(Q_I+\Lambda),\qquad
 \frac{\partial S_E}{\partial\omega_i}=2\pi i(J_i-\Lambda).
\end{equation}
Under a common rescaling of the chemical potentials, $S_E$ is homogeneous of degree one. Euler's identity therefore gives at the saddle
\begin{equation}
 S_E=2\pi i\left(\sum_{I=1}^d(Q_I+\Lambda)\Delta_I+
 \sum_{i=1}^2(J_i-\Lambda)\omega_i\right).
\end{equation}
Using \eqref{constraint} in \eqref{leg}, we obtain \cite{Hosseini:2017mds,Cabo-Bizet:2018ehj,Choi:2018hmj,Benini:2018ywd}
\begin{equation}\label{saddles}
 \mathcal S=2\pi i\Lambda .
\end{equation}
A real and positive entropy thus corresponds to $\Lambda=-is$ with $s>0$. For the entropy function \eqref{se}, equations \eqref{station} read
\begin{align}
 Q_I+\Lambda&=-\frac{N^2}{4\omega_1\omega_2}\sum_{J,K=1}^d C_{IJK}\Delta_J\Delta_K,\label{el}\\
 J_i-\Lambda&=\frac{N^2}{12\omega_1\omega_2\omega_i}\sum_{I,J,K=1}^d C_{IJK}\Delta_I\Delta_J\Delta_K .\label{ang}
\end{align}
A standard way to solve the extremization problem is to find a relation among the derivatives in \eqref{station} in which the chemical potentials no longer appear. In the STU model the numerator of \eqref{se} is proportional to $\Delta_1\Delta_2\Delta_3$. The product of the three equations \eqref{el} and the product of the two equations \eqref{ang} then contain the same combination $(\Delta_1\Delta_2\Delta_3)^2/(\omega_1\omega_2)^3$, giving
\begin{equation}
 \prod_{I=1}^3(Q_I+\Lambda)+\frac{N^2}{2}(J_1-\Lambda)(J_2-\Lambda)=0 .
\end{equation}
For $\Lambda=-is$ the imaginary and real parts give, respectively,
\begin{align}
 s^2&=\sum_{I<J} Q_IQ_J-\frac{N^2}{2}(J_1+J_2),\\
 \left(\sum_{I=1}^3 Q_I+\frac{N^2}{2}\right)s^2
 &=Q_1Q_2Q_3+\frac{N^2}{2}J_1J_2 .
\end{align}
The first equation gives the entropy through \eqref{saddles} when the argument of the square root is positive. Substituting it into the second gives the nonlinear constraint among the charges. The difficulty in extending this argument already arises for $T^{1,1}$, where the extremization problem was studied in \cite{Lanir:2019abx,Cassani:2024tvk} and discussed in \cite{Amariti:2019mgp} without obtaining a cubic equation for $\Lambda$. We now consider the $L^{p,q,r}$ family, which includes the conifold, and show that an exact relation exists with higher powers of $\Lambda$.

\section{The \texorpdfstring{$L^{p,q,r}$}{L(p,q,r)} family}
\label{sec:lpqr}
Restricting to the chemical potentials associated with the four vertices of the $L^{p,q,r}$ toric diagram, we obtain the entropy function \cite{Benvenuti:2005ja,Butti:2005sw,Franco:2005sm,Amariti:2019mgp}
\begin{equation}\label{lpse}
 S_E=-\frac{i\pi N^2}{\omega_1\omega_2}
 \big((p+q-r)\Delta_1\Delta_2\Delta_3+p\Delta_1\Delta_2\Delta_4
 +q\Delta_1\Delta_3\Delta_4+r\Delta_2\Delta_3\Delta_4\big),
\end{equation}
with the chemical potentials constrained by \eqref{constraint}. The vertices in \eqref{lpse} are labeled in the cyclic order $1,2,4,3$. The conifold \cite{Klebanov:1998hh,Gubser:1998vd} corresponds to $p=q=r=1$, where the four coefficients in the numerator of \eqref{lpse} are equal and, as we will see below, further simplifications occur.

\subsection{The polynomial for the Lagrange multiplier}
For a quadrilateral, $pqr(p+q-r)\neq0$, so that the rescaling is well defined. Additional perimeter points are included in the analysis of section 6.1.
Each coefficient multiplies the product of three chemical potentials. Multiplying each $\Delta_I$ by the coefficient of the term from which it is absent therefore makes all four coefficients equal. In terms of
\begin{equation}
 (c_1,c_2,c_3,c_4)\equiv(r,q,p,p+q-r),\qquad
 \Gamma\equiv-i\pi N^2\prod_{I=1}^4c_I ,
\end{equation}
the entropy function is $\Gamma$ times the third elementary symmetric polynomial in $\Delta_I/c_I$, divided by $\omega_1\omega_2$. The derivatives in these variables are
\begin{equation}\label{eq:lpder}
\begin{aligned}
 a_I&\equiv\frac{c_I}{\Gamma}\frac{\partial S_E}{\partial\Delta_I}
 =\frac{2\pi i c_I}{\Gamma}(Q_I+\Lambda),\\
 \eta&\equiv\frac{1}{\Gamma^2}\frac{\partial S_E}{\partial\omega_1}
 \frac{\partial S_E}{\partial\omega_2}
 =\left(\frac{2\pi i}{\Gamma}\right)^2(J_1-\Lambda)(J_2-\Lambda).
\end{aligned}
\end{equation}
Writing $\sigma_k$ for the elementary symmetric polynomial of degree $k$ in the four $a_I$, the relation may be verified directly before imposing the saddle equations. Indeed, for $z_I=(\Delta_I/c_I)/\sqrt{\omega_1\omega_2}$ and $e_3(z)=\sum_{I<J<K}z_Iz_Jz_K$, the derivatives give
\begin{equation}\label{eq:e3grad}
 a_I=\frac{\partial e_3(z)}{\partial z_I},\qquad \eta=e_3(z)^2 .
\end{equation}
The determinant of the matrix of second derivatives of $e_3(z)$ is given by
\begin{equation}\label{eq:e3det}
 \det\left(\frac{\partial^2e_3(z)}{\partial z_I\partial z_J}\right)
 =16\prod_{I=1}^4z_I
 -4 e_3(z) \sum_{I=1}^4z_I
 \end{equation}
Its square and its cube can be expressed in terms of the $a_I$ and $\eta$ using \eqref{eq:e3grad}, giving the relation
\begin{equation}\label{lpPhi}
\begin{aligned}
\Phi\equiv{}&\big((\sigma_1^2-4\sigma_2)^2-96(\eta\sigma_1-2\sigma_4)\big)^3\\
&-\Big( 432\eta(8\eta-\sigma_1^3+4\sigma_1\sigma_2-8\sigma_3)
 +384(\sigma_1^2-4\sigma_2)(\eta\sigma_1-2\sigma_4)\\
&\hspace{12mm}+(\sigma_1^2-4\sigma_2)
 \big((\sigma_1^2-4\sigma_2)^2-96(\eta\sigma_1-2\sigma_4)\big)\Big)^2=0 .
\end{aligned}
\end{equation}
Substituting \eqref{eq:lpder} into \eqref{lpPhi}, the coefficient of $\Lambda^{12}$ is
\begin{equation}
 2^{14}3^3pqr(p+q-r)(p-r)^4(q-r)^4
 \left(\frac{2\pi i}{\Gamma}\right)^{12}.
\end{equation}
Thus the degree in $\Lambda$ is twelve for the generic member of the family. For the conifold the four $a_I$ have the same coefficient of $\Lambda$. Substituting $p=q=r=1$ into \eqref{lpPhi}, the terms of degrees twelve, eleven and ten cancel, while the coefficient of $\Lambda^9$ is
\begin{equation}
 2^{18}3^3(-2/N^2)^9 .
\end{equation}

\subsection{The conifold with R-charge and baryonic charge}
When restricting the charges, spurious roots can appear in the polynomial for $\Lambda$. For the conifold, when only the R-charge and baryonic charge are turned on, the extremization equations give a quintic equation in $\Lambda$. In this case two vertex potentials take the value $\Delta_R/2+\Delta_B$ and the other two take the value $\Delta_R/2-\Delta_B$. Equation \eqref{lpse} and the affine constraint reduce to
\begin{equation}
 S_E=\frac{i\pi N^2}{2\omega_1\omega_2}(4\Delta_B^2\Delta_R-\Delta_R^3),
 \qquad 2\Delta_R-\omega_1-\omega_2=1 .
\end{equation}
The shift in the R-charge is now $2\Lambda$, while the baryonic charge is unshifted. The two derivatives with respect to $\Delta_R,\Delta_B$ give
\begin{align}
 3\Delta_R^2-4\Delta_B^2&=-\frac{4\omega_1\omega_2}{N^2}(Q_R+2\Lambda),\\
 2\Delta_R\Delta_B&=\frac{\omega_1\omega_2}{N^2}Q_B ,
\end{align}
and the angular equations give
\begin{equation}
 \Delta_R(\Delta_R^2-4\Delta_B^2)
 =\frac{4\omega_1\omega_2\omega_i}{N^2}(J_i-\Lambda).
\end{equation}
Eliminating $\Delta_B$ by the second charge equation leaves a quadratic equation for $\Delta_R^2/(\omega_1\omega_2)$. Its common root with the product of the angular equations gives
\begin{equation}\label{quintic}
\begin{aligned}
0={}&16N^2(J_1-\Lambda)(J_2-\Lambda)\big(4(Q_R+2\Lambda)^3
 -9Q_B^2(Q_R+2\Lambda)\\
 &\qquad+27N^2(J_1-\Lambda)(J_2-\Lambda)\big)
 -Q_B^2\big(Q_B^2-4(Q_R+2\Lambda)^2\big)^2 .
\end{aligned}
\end{equation}
Writing the right-hand polynomial as
\begin{equation}
 \sum_{k=0}^5\epsilon_k\Lambda^k=0,\qquad \epsilon_5=512N^2 ,
\end{equation}
allows us to determine a purely imaginary root by separating its real and imaginary parts. A similar analysis of a polynomial of higher degree in $\Lambda$ at leading order in $N$ was carried out in \cite{David:2025pby} for four-dimensional SCFTs associated with wrapped M5-branes. Setting $\Lambda=-is$ in \eqref{quintic} gives
\begin{equation}
 \epsilon_4s^4-\epsilon_2s^2+\epsilon_0=0,\qquad
 \epsilon_5s^4-\epsilon_3s^2+\epsilon_1=0 .
\end{equation}
Eliminating $s^4$ determines the entropy,
\begin{equation}
 \mathcal S=2\pi\sqrt{\frac{\epsilon_4\epsilon_1-\epsilon_5\epsilon_0}
 {\epsilon_4\epsilon_3-\epsilon_5\epsilon_2}} .
\end{equation}
We assume both numerator and denominator are nonvanishing and the argument of the square root is positive.
The remaining equation imposes the charge constraint
\begin{equation}
 (\epsilon_4\epsilon_1-\epsilon_5\epsilon_0)^2+
 (\epsilon_4\epsilon_3-\epsilon_5\epsilon_2)(\epsilon_0\epsilon_3-\epsilon_2\epsilon_1)=0 .
\end{equation}
When $Q_B=0$, the universal branch gives
\begin{equation}
 \mathcal S=2\pi\sqrt{\frac34 Q_R^2-\frac{27N^2}{32}(J_1+J_2)} .
\end{equation}
The charge conventions translate to $Q_R=2Q_R^{\rm grav}$, $Q_B=4Q_3/3$ and $N^2=8\pi/(27G_5g^3)$. For equal angular momenta, the equivalence between the gravitational attractor equations and the extremization of the entropy function was established in \cite{Benini:2020gjh}. The quintic obtained above therefore also follows from the attractor equations.

\section{Toric diagrams with more than four vertices}
\label{sec:morevertices}
The relation obtained for the $L^{p,q,r}$ family relies on the form of $S_E$ for a toric diagram with four external vertices. For diagrams with more vertices, we can construct a polynomial in $\Lambda$ by first treating the combinations $Q_I+\Lambda$ as independent parameters. We illustrate the construction for $dP_2$ before discussing the general case.

\subsection{The \texorpdfstring{$dP_2$}{dP2} example}
The toric diagram of $dP_2$ has five external vertices, which we take to be
\begin{equation}
 w_1=(-1,-1),\quad w_2=(0,-1),\quad w_3=(1,0),\quad w_4=(0,1),\quad w_5=(-1,0).
\end{equation}
The determinants in \eqref{detC} give the following nonzero coefficients of $S_E$, listed for $I<J<K$,
\begin{equation}\label{dpC}
\begin{aligned}
 C_{123}=C_{125}=C_{145}&=1,\\
 C_{124}=C_{135}=C_{234}=C_{235}=C_{245}=C_{345}&=2,\\
 C_{134}&=3 .
\end{aligned}
\end{equation}
The other orderings follow by symmetry. We write the extremization equations for the $\Delta_I$ as
\begin{equation}\label{dpq}
 h_I\equiv Q_I+\Lambda=-\frac{N^2}{4\omega_1\omega_2}\sum_{J,K=1}^5 C_{IJK}\Delta_J\Delta_K .
\end{equation}
The product of the two equations for the $\omega_i$, using \eqref{dpq}, gives
\begin{equation}\label{dpa}
 (J_1-\Lambda)(J_2-\Lambda)=\frac{1}{9\omega_1\omega_2}\left(\sum_{I=1}^5h_I\Delta_I\right)^2 .
\end{equation}
The five equations \eqref{dpq} can be used to eliminate five of the fifteen products $\Delta_I\Delta_J/(\omega_1\omega_2)$, with $I\leq J$, appearing in \eqref{dpa}. With the coefficients \eqref{dpC}, we can solve, without loss of generality, for the products involving $\Delta_1\Delta_2,\Delta_1\Delta_3,\Delta_1\Delta_4,\Delta_2\Delta_3,\Delta_3\Delta_4$. The right-hand side of \eqref{dpa} can then be expressed as a linear combination of a constant and the ten remaining products, with coefficients depending only on the $h_I$.

We now consider \eqref{dpa} and the ten equations obtained by multiplying it by each of the remaining products. For $dP_2$, the right-hand sides of these equations can again be expressed as linear combinations of the same eleven quantities. Denoting them by
\begin{equation}\label{dpbasis}
 b_1\equiv1,\qquad (b_2,\ldots,b_{11})\equiv\frac{1}{\omega_1\omega_2}(\Delta_1^2,\ldots,\Delta_5^2,\Delta_1\Delta_5,\Delta_2\Delta_4,\Delta_2\Delta_5,\Delta_3\Delta_5,\Delta_4\Delta_5),
\end{equation}
we define the matrix $\mathsf K(h)$, with $h$ denoting the five $h_I$, through the relations
\begin{equation}\label{dpmult}
 (J_1-\Lambda)(J_2-\Lambda)b_\nu=\sum_{\mu=1}^{11}K_{\mu\nu}(h)b_\mu,\qquad \nu=1,\ldots,11 .
\end{equation}
The first column of $\mathsf K(h)$ is determined by substituting the solutions of \eqref{dpq} into \eqref{dpa}. This gives $K_{I+1,1}=h_I^2/9$, for $I=1,\ldots,5$, and, for example,
\begin{equation}
 K_{8,1}=\frac{2}{27}(2h_1-3h_2)(2h_3-h_4).
\end{equation}
The other ten columns are determined by substituting the right-hand side of \eqref{dpa} into \eqref{dpmult}. We write $K_{1\nu}$ and $K_{\mu\nu}$, with $\mu>1$, as polynomials of degree four and three, respectively, in the $h_I$. Substituting \eqref{dpq} and multiplying by $(\omega_1\omega_2)^4$, we determine their coefficients by comparing polynomials of degree eight in the $\Delta_I$. The linear system for these coefficients has a unique solution for the toric data \eqref{dpC}.

The system \eqref{dpmult} admits a nontrivial solution, as $b_1=1$. We thus obtain
\begin{equation}\label{dp30}
\Phi(\Lambda,Q_I,J_{1,2})\equiv\det\!\left((J_1-\Lambda)(J_2-\Lambda)\mathbf 1_{11}-\mathsf K(Q_I+\Lambda)\right)=0 ,
\end{equation}
where $\mathbf 1_{11}$ is the identity matrix. While the highest possible power of $\Lambda$ in \eqref{dp30} is $\Lambda^{33}$, here we find that it reduces to $\Lambda^{30}$. This is analogous to the reduction from degree twelve to degree nine when restricting the $L^{p,q,r}$ family to $T^{1,1}$. The origin of this reduction can be understood by dividing the first row of the matrix in \eqref{dp30} by $\Lambda$ and multiplying the first column by $\Lambda$, leaving the determinant unchanged. All entries are then at most cubic in $\Lambda$. Evaluating $\mathsf K(h)$ at $h_I=1$, we find that the matrix of the coefficients of $\Lambda^3$ and its square both have rank eight. Contracting the quadratic contribution from $\mathsf K(h)$ with the left and right null vectors of this matrix gives zero, while the contribution from $(J_1-\Lambda)(J_2-\Lambda)$ is nondegenerate. The eight cubic and three quadratic contributions then account for the highest power $\Lambda^{30}$ in \eqref{dp30}.

\subsection{A general construction}
The construction for $dP_2$ can be extended to toric diagrams with an arbitrary number $d$ of external points, by extending the sums in \eqref{dpq} and \eqref{dpa} accordingly.

At fixed $\omega_1$ and $\omega_2$, the $h_I=Q_I+\Lambda$ defined in \eqref{dpq} have degree two in the $\Delta_I$, while the product $(J_1-\Lambda)(J_2-\Lambda)$ in \eqref{dpa} has degree six. We therefore look for a relation of total degree $2m$ in the $\Delta_I$, with $m$ to be determined,
\begin{equation}\label{general}
 \Phi(\Lambda,Q_I,J_{1,2})=\sum_{k=0}^{\lfloor m/3\rfloor}p_{m-3k}(h_1,\ldots,h_d)(J_1-\Lambda)^k(J_2-\Lambda)^k=0,
\end{equation}
where $p_{m-3k}$ is a homogeneous polynomial of degree $m-3k$ in the $h_I$. Each term has degree $2(m-3k)+6k=2m$ in the $\Delta_I$, and the requirement $m-3k\geq0$ fixes the upper limit of the sum.

Substituting \eqref{dpq} and \eqref{dpa} into \eqref{general} and multiplying by $(\omega_1\omega_2)^m$, we obtain a homogeneous polynomial of degree $2m$ in the $\Delta_I$. Requiring this polynomial to vanish identically gives a linear system for the coefficients of the $p_{m-3k}$. Starting from $m=3$, we increase $m$ until a nontrivial relation involving $(J_1-\Lambda)(J_2-\Lambda)$ is found. As shown in appendix \ref{app:degree}, we can choose the coefficients $p_{m-3k}$ with no common factor so that $\Phi$ is irreducible in $\Lambda$ and the independent charges.

For generic fixed $h_I$, each solution of \eqref{dpq} determines a value of $(J_1-\Lambda)(J_2-\Lambda)$ through \eqref{dpa}. The lowest possible degree of \eqref{general} in $(J_1-\Lambda)(J_2-\Lambda)$ is therefore equal to the number of such distinct values.

The degree in $\Lambda$ is obtained by substituting $h_I=Q_I+\Lambda$ into \eqref{general}. Each term in \eqref{general} has degree at most $m-k$ in $\Lambda$, because $p_{m-3k}$ has degree $m-3k$ in the $h_I$. The actual degree depends on the coefficients $C_{IJK}$, but a case-by-case analysis of the polynomial does not reveal a general relation between its degree and the geometry of the toric diagram.

Differentiating \eqref{leg} at the saddle with respect to the conserved charges and using \eqref{saddles}, we can reconstruct the chemical potentials from any simple root of \eqref{general} corresponding to a saddle:
\begin{equation}\label{eq:reconstruct-potentials}
 \Delta_I=-\frac{\partial\Lambda}{\partial Q_I}
 =\frac{\partial_{Q_I}\Phi}{\partial_\Lambda\Phi},
 \qquad
 \omega_i=-\frac{\partial\Lambda}{\partial J_i}
 =\frac{\partial_{J_i}\Phi}{\partial_\Lambda\Phi}.
\end{equation}
The constraint \eqref{constraint} is automatically satisfied by \eqref{eq:reconstruct-potentials}, as $\Phi$ depends on the charges and $\Lambda$ only through $Q_I+\Lambda$ and $J_i-\Lambda$. For each simple root, provided that $\omega_1\omega_2\neq0$, we can check whether it corresponds to a saddle by substituting the chemical potentials obtained from \eqref{eq:reconstruct-potentials} into \eqref{el} and \eqref{ang}. For multiple roots or when $\omega_1\omega_2=0$, one must return to the original extremization equations.

\section{Entropy near the universal black hole}
\label{sec:expansion}
The equations obtained in sections \ref{sec:lpqr} and \ref{sec:morevertices} determine the Lagrange multiplier algebraically, but their degree makes it difficult to extract an explicit expression for the entropy in terms of the conserved charges. In this section we focus on the solution that reproduces the entropy of the universal black hole in the limit of vanishing mesonic and baryonic charges.

The universal black hole can be obtained from the consistent truncation of type IIB supergravity on $SE_5$ to five-dimensional minimal gauged supergravity \cite{Buchel:2006gb,Gauntlett:2007ma}. Its entropy has been reproduced from the large $N$ limit of the superconformal index in \cite{Benini:2020gjh}. Further evidence for the universal structure of the index has been obtained in \cite{Choi:2023tiq}, where the parallelogram ansatz has been studied for a large class of four-dimensional $\mathcal N=1$ SCFTs. The gravitational interpretation of other saddles of the index was discussed in \cite{Cabo-Bizet:2019eaf,Cabo-Bizet:2020nkr}, and in the case of $\mathcal N=4$ SYM a class of Bethe Ansatz solutions has been identified with complex Euclidean black holes \cite{Aharony:2021zkr}. The contribution of other saddles of the index has been studied in \cite{Choi:2022asl}, where the multi-cut solutions account for the ramp of the supersymmetric spectral form factor of $\mathcal N=4$ SYM. The different roots of the equation for $\Lambda$ should not be confused with these saddles of the index. We leave the physical interpretation of the other roots of $\Phi(\Lambda,Q_I,J_{1,2})=0$ for future investigations.

In the following we expand the extremization equations for $S_E$ in the mesonic and baryonic charges around the solution corresponding to the universal black hole.

\subsection{Expansion in the non-R charges}
The superconformal R-charges $r_I$ associated with the points of the toric diagram satisfy $\sum_{I=1}^d r_I=2$, while the mesonic and baryonic charges $f_{\alpha I}$ satisfy $\sum_{I=1}^d f_{\alpha I}=0$, with $\alpha=1,\ldots,d-1$. We can thus write the chemical potentials as
\begin{equation}\label{eq:flbasis}
 \Delta_I=r_I\Delta_R+\sum_{\alpha=1}^{d-1}f_{\alpha I}\Delta_\alpha .
\end{equation}
The charges conjugated to $\Delta_R$ and $\Delta_\alpha$ are
\begin{equation}\label{eq:flcharges}
 Q_R=\sum_{I=1}^d r_I Q_I,\qquad F_\alpha=\sum_{I=1}^d f_{\alpha I}Q_I ,
\end{equation}
and the constraint \eqref{constraint} becomes
\begin{equation}\label{eq:Rconstraint}
 2\Delta_R-\omega_1-\omega_2=1 .
\end{equation}
The coefficients of the two-point functions of the conserved currents at the conformal fixed point satisfy \cite{Anselmi:1997am,Intriligator:2003jj,Barnes:2005bm}
\begin{equation}\label{eq:tauR}
 \tau_{RR}=\frac{16}{3}a_{\rm CFT},\qquad \tau_{R\alpha}=0 ,
\end{equation}
where the first equality holds at leading order in $N$. At the same order the triangle anomalies are related to these coefficients by
\begin{equation}\label{eq:triangletau}
 \operatorname{Tr} R^3=\frac23\tau_{RR},\qquad \operatorname{Tr}R^2F_\alpha=0,\qquad \operatorname{Tr}RF_\alpha F_\beta=-\frac13\tau_{\alpha\beta} .
\end{equation}
Here $R$ and $F_\alpha$ in the traces denote the generators of the corresponding symmetries. In the original basis the triangle anomalies are $N^2 C_{IJK}/2$, and the relations \eqref{eq:tauR} and \eqref{eq:triangletau} give
\begin{equation}\label{eq:tauFull}
 \frac{3N^2}{2}\sum_{K=1}^d C_{IJK}r_K=\frac34\tau_{RR}-\tau_{IJ},
\end{equation}
with
\begin{equation}\label{eq:taublock}
 \tau_{\alpha\beta}=\sum_{I,J=1}^d f_{\alpha I}\tau_{IJ}f_{\beta J} .
\end{equation}
The coefficients $\tau_{IJ}$ can thus be computed from the toric diagram by using the superconformal R-charges. The relation between these coefficients and the geometry of $SE_5$ has been studied from both the field theory and the supergravity perspectives \cite{Tachikawa:2005tq,Barnes:2005bw,Martelli:2005tp,Martelli:2006yb,Benvenuti:2006xg,Butti:2005vn,Lee:2006ru}. In the supergravity description, $\tau_{IJ}$ is proportional to the gauge kinetic matrix evaluated at the AdS vacuum. Unitarity ensures that $\tau_{IJ}$ and its non-R block $\tau_{\alpha\beta}$ are positive definite for independent conserved currents. We assume that their leading large-$N$ contributions are nondegenerate. In the basis \eqref{eq:flbasis}, the matrix $\sum_{K=1}^d C_{IJK}r_K$ is block diagonal, with the two blocks proportional to $\tau_{RR}$ and $\tau_{\alpha\beta}$, respectively. Its nondegeneracy ensures that the $h_I$ appearing in \eqref{dpq} are independent.

Using \eqref{eq:triangletau} we can write the entropy function \eqref{se} as
\begin{equation}\label{eq:serfl}
 S_E=-\frac{i\pi}{3\omega_1\omega_2}\left( \frac23\tau_{RR}\Delta_R^3-\Delta_R\sum_{\alpha,\beta=1}^{d-1}\tau_{\alpha\beta}\Delta_\alpha\Delta_\beta+\frac{N^2}{2}\sum_{\alpha,\beta,\gamma=1}^{d-1}C_{\alpha\beta\gamma}\Delta_\alpha\Delta_\beta\Delta_\gamma\right),
\end{equation}
where
\begin{equation}\label{eq:Cfl}
 C_{\alpha\beta\gamma}=\sum_{I,J,K=1}^d C_{IJK}f_{\alpha I}f_{\beta J}f_{\gamma K} .
\end{equation}
For $F_\alpha=0$, the extremization equations with respect to $\Delta_\alpha$ are solved by $\Delta_\alpha=0$, and the remaining equations give
\begin{equation}\label{eq:universal}
 \left(\frac{Q_R}{2}+\Lambda\right)^3+\frac38\tau_{RR}(J_1-\Lambda)(J_2-\Lambda)=0 .
\end{equation}
The imaginary and real parts of \eqref{eq:universal} for $\Lambda=-is$ give, respectively,
\begin{equation}\label{eq:universalS}
 \frac{\mathcal S^2}{4\pi^2}=\frac34Q_R^2-\frac38\tau_{RR}(J_1+J_2),
\end{equation}
\begin{equation}\label{eq:universalconstraint}
 \left(\frac32Q_R+\frac38\tau_{RR}\right)\frac{\mathcal S^2}{4\pi^2}=\frac{Q_R^3}{8}+\frac38\tau_{RR}J_1J_2 .
\end{equation}
These reproduce the entropy and the nonlinear constraint among the charges of the universal black hole \cite{Benini:2020gjh}, including the case of equal angular momenta of \cite{Gutowski:2004ez}.

We now turn on the mesonic and baryonic charges while keeping the R-charge fixed, i.e.
\begin{equation}\label{eq:chargeexpansion}
 Q_I=\frac{Q_R}{2}+\delta Q_I,\qquad \sum_{I=1}^d r_I\delta Q_I=0 .
\end{equation}
We expand in the non-R charges $F_\alpha$ at fixed $Q_R$ and $\Lambda$. In the basis \eqref{eq:flbasis}, the extremization equations for $\Delta_R$ and $\Delta_\alpha$ become
\begin{equation}\label{eq:Rextr}
 \frac{Q_R}{2}+\Lambda=-\frac{1}{6\omega_1\omega_2}\left(\tau_{RR}\Delta_R^2-\frac12\sum_{\alpha,\beta}\tau_{\alpha\beta}\Delta_\alpha\Delta_\beta\right),
\end{equation}
\begin{equation}\label{eq:Fextr}
 F_\alpha=\frac{1}{3\omega_1\omega_2}\left(\Delta_R\sum_\beta\tau_{\alpha\beta}\Delta_\beta-\frac{3N^2}{4}\sum_{\beta,\gamma}C_{\alpha\beta\gamma}\Delta_\beta\Delta_\gamma\right).
\end{equation}
At zeroth order in the non-R charges, \eqref{eq:Rextr} gives $\Delta_R^2/(\omega_1\omega_2)=-3(Q_R+2\Lambda)/\tau_{RR}$. Substituting this expression into \eqref{eq:Fextr} and keeping only the terms linear in the $\Delta_\alpha$, we obtain
\begin{equation}\label{eq:ufirst}
 \Delta_\alpha=-\frac{\tau_{RR}\Delta_R}{Q_R+2\Lambda}\sum_\beta(\tau^{-1})_{\alpha\beta}F_\beta+\ldots .
\end{equation}
Here $(\tau^{-1})_{\alpha\beta}$ is the inverse of the non-R block. The denominator is nonvanishing at the universal saddle with positive entropy. The nondegeneracy of $\tau_{\alpha\beta}$ ensures that the extremization equations admit a local solution around $\Delta_\alpha=0$.
At quadratic order in the non-R charges, by plugging \eqref{eq:ufirst} into the extremization equations and following the analysis of section \ref{sec:legendre}, we obtain
\begin{equation}\label{eq:quadraticlambda}
 (\tfrac{Q_R}{2}+\Lambda)^3+\tfrac38\tau_{RR}(J_1-\Lambda)(J_2-\Lambda)-\tfrac38\tau_{RR}(\tfrac{Q_R}{2}+\Lambda)\sum_{\alpha,\beta=1}^{d-1}F_\alpha(\tau^{-1})_{\alpha\beta}F_\beta+\ldots=0 .
\end{equation}
At second order in the expansion in the non-R charges, we thus recover a cubic equation in $\Lambda$, independently of the toric diagram. The imaginary and real parts of \eqref{eq:quadraticlambda} for $\Lambda=-is$ give, respectively,
\begin{equation}\label{eq:entropyquadratic}
\frac{\mathcal S^2}{4\pi^2}=\frac34 Q_R^2-\frac38\tau_{RR}\left(J_1+J_2+\sum_{\alpha,\beta=1}^{d-1}F_\alpha(\tau^{-1})_{\alpha\beta}F_\beta\right)+\ldots
\end{equation}
\begin{equation}\label{eq:flconstraint}
 \left(\frac32Q_R+\frac38\tau_{RR}\right)\frac{\mathcal S^2}{4\pi^2}=\frac{Q_R^3}{8}+\frac38\tau_{RR}J_1J_2-\frac{3\tau_{RR}Q_R}{16}\sum_{\alpha,\beta=1}^{d-1}F_\alpha(\tau^{-1})_{\alpha\beta}F_\beta+\ldots .
\end{equation}
For example, when varying the non-R charges at fixed $Q_R$ and equal angular momenta, the common angular momentum varies according to \eqref{eq:flconstraint} and therefore also contributes to the change in $\mathcal S^2$ through \eqref{eq:entropyquadratic}.
At this order the dependence on the non-R charges is entirely determined by $\tau_{\alpha\beta}$. Using \eqref{eq:flcharges} and \eqref{eq:tauR}, we can also express their contribution in terms of the complete matrix $\tau_{IJ}$,
\begin{equation}\label{eq:fullTauInverse}
 \sum_{\alpha,\beta=1}^{d-1}F_\alpha(\tau^{-1})_{\alpha\beta}F_\beta=\sum_{I,J=1}^d Q_I(\tau^{-1})_{IJ}Q_J-\frac{Q_R^2}{\tau_{RR}} .
\end{equation}
At higher orders in the non-R charges, the coefficients $C_{\alpha\beta\gamma}$ also enter through \eqref{eq:Fextr}. To determine these corrections, we use \eqref{dpq} and \eqref{dpa} to write the equation for $\Lambda$ as
\begin{equation}\label{eq:exact-flambda}
\frac{4}{9N^2}\frac{\left(\sum_I h_I\Delta_I\right)^3}{\sum_{I,J,K}C_{IJK}\Delta_I\Delta_J\Delta_K}+(J_1-\Lambda)(J_2-\Lambda)=0.
\end{equation}
The first term of \eqref{eq:exact-flambda} is stationary with respect to the $\Delta_I$ at fixed $h_I$ on the solutions of \eqref{dpq}.
Eliminating $\omega_1\omega_2$ between \eqref{eq:Rextr} and \eqref{eq:Fextr}, we obtain
\begin{equation}\label{eq:urecursion}
\begin{aligned}
&(Q_R+2\Lambda)\left(\Delta_R\sum_\beta\tau_{\alpha\beta}\Delta_\beta-\frac{3N^2}{4}\sum_{\beta,\gamma}C_{\alpha\beta\gamma}\Delta_\beta\Delta_\gamma\right)\\
&\qquad=-F_\alpha\left(\tau_{RR}\Delta_R^2-\frac12\sum_{\beta,\gamma}\tau_{\beta\gamma}\Delta_\beta\Delta_\gamma\right).
\end{aligned}
\end{equation}
Starting from the first-order solution \eqref{eq:ufirst}, we can use \eqref{eq:urecursion} to determine the non-R chemical potentials recursively at fixed $\Delta_R$.

At cubic order in the non-R charges, the expansion of \eqref{eq:exact-flambda} gives a term involving the contraction of $C_{\alpha\beta\gamma}$ with three non-R charges through the inverse of $\tau_{\alpha\beta}$. This term is independent of $\Lambda$ and thus enters explicitly only the constraint \eqref{eq:flconstraint}. It may nevertheless affect the entropy through the variation of the angular momenta required by this constraint. The details of the calculation are given in appendix \ref{app:symmetric}.

At fourth order in the non-R charges, a term proportional to $(Q_R+2\Lambda)^{-1}$ appears in the expansion of \eqref{eq:exact-flambda}. Unless its coefficient vanishes, the equation for $\Lambda$ is no longer cubic. In the next section we relate the vanishing of this coefficient to the symmetric space condition.

\subsection{Symmetric spaces}\label{sec:symmetric}

The examples discussed in sections \ref{sec:lpqr} and \ref{sec:morevertices} suggest that the degree of the equation for $\Lambda$ generally increases with the number of external points of the toric diagram. However, while the equation for the conifold has degree nine, the $L^{0,b,0}$ family admits a cubic equation for an arbitrarily large number of external points \cite{Amariti:2019mgp}. The difference between these examples can be understood from their very special geometries, whose sections parametrize a symmetric space in the latter case.

Indeed, the symmetric space condition was used in \cite{Kunduri:2006ek} to construct supersymmetric rotating AdS$_5$ black holes and, more recently, to obtain their entropy from the on-shell action computed through equivariant localization \cite{Colombo:2025yqy}. Although this condition is sufficient for the equation for $\Lambda$ to be cubic, it is not clear a priori whether it is also necessary. In this section we address this question directly from the field theory perspective, using the expansion in the non-R charges.

As shown in appendix \ref{app:degree}, if $\Phi$ is cubic in $\Lambda$, the right-hand side of \eqref{dpa} is a homogeneous cubic polynomial in the $h_I$. The expansion up to third order in the non-R charges is therefore exact and, using the anomaly relations \eqref{eq:tauR}--\eqref{eq:tauFull}, gives \eqref{eq:exactcubic} below.

At fourth order, this requires the coefficient of $(Q_R+2\Lambda)^{-1}$ to vanish for arbitrary $F_\alpha$. Using \eqref{eq:ufirst} and the nondegeneracy of $\tau_{\alpha\beta}$, we obtain
\begin{equation}\label{eq:quarticcondition}
\left(\sum_{\alpha,\beta}\tau_{\alpha\beta}\Delta_\alpha \Delta_\beta\right)^2
=\frac{9N^4\tau_{RR}}8\sum_{\alpha,\ldots,\zeta}
C_{\alpha\beta\gamma}(\tau^{-1})_{\alpha\delta}C_{\delta\epsilon\zeta}
\Delta_\beta \Delta_\gamma \Delta_\epsilon \Delta_\zeta,
\end{equation}
for arbitrary $\Delta_\alpha$. The derivation is given in appendix \ref{app:symmetric}.

The condition \eqref{eq:quarticcondition} can also be expressed using the trial central charge in \cite{Butti:2005vn}: its quadratic and cubic variations at the superconformal point are precisely the contractions appearing in \eqref{eq:quarticcondition}. For purely baryonic variations, the contraction $\sum_{\beta,\gamma}C_{\alpha\beta\gamma}\Delta_\beta\Delta_\gamma$ vanishes for baryonic $\alpha$, but need not vanish for mesonic $\alpha$.

To compare with the symmetric space condition in supergravity, we return to the original basis of chemical potentials $\Delta_I$. The cubic equation \eqref{eq:exactcubic} implies the following identity, derived in appendix \ref{app:symmetric},
\begin{equation}\label{eq:fullcondition}
\sum_{A,B,C,D}C_{IAB}(\tau^{-1})_{AC}(\tau^{-1})_{BD}C_{C(JK}C_{LM)D}
=\frac{16}{9N^4\tau_{RR}}\tau_{I(J}C_{KLM)}.
\end{equation}
The parentheses denote symmetrization over the indices $J,K,L,M$. The contractions with $(\tau^{-1})_{IJ}$ involve only the inverse of the matrix of the current two-point function coefficients.

To avoid confusion with the field theory notation, we denote the cubic coefficients of five-dimensional gauged supergravity by $\widetilde C_{IJK}$ and use $\widetilde\tau_{IJ}$ for twice the gauge kinetic matrix in the conventions of \cite{Kunduri:2006ek}. The symmetric space condition\footnote{Throughout this paper, the symmetric space condition refers to \eqref{eq:sugracondition}. In general, the local symmetry of the scalar manifold alone is a weaker requirement, as illustrated by the symmetric non-Jordan family \cite{Gunaydin:2003yx}.} requires the existence of a constant symmetric tensor $\widetilde C^{IJK}$ satisfying \cite{Gunaydin:1983bi,Kunduri:2006ek}
\begin{equation}\label{eq:sugracondition}
\sum_{J,K}\widetilde C^{IJK}\widetilde C_{J(LM}\widetilde C_{NP)K}
=\frac43\delta^I_{(L}\widetilde C_{MNP)}.
\end{equation}
Contracting \eqref{eq:fullcondition} with the inverse of $\tau_{IJ}$ and multiplying by $3N^4\tau_{RR}/4$, we obtain
\begin{equation}\label{eq:fieldcondition}
\frac{3N^4\tau_{RR}}4\sum_{A,B,C,J,K}
(\tau^{-1})_{IA}(\tau^{-1})_{JB}(\tau^{-1})_{KC}
C_{ABC}C_{J(LM}C_{NP)K}
=\frac43\delta^I_{(L}C_{MNP)}.
\end{equation}
In field theory the contractions with $(\tau^{-1})_{IJ}$ do not correspond to raising indices. In supergravity, $\widetilde\tau_{IJ}$ at the AdS vacuum provides the metric for such contractions. The combination contracting $C_{J(LM}C_{NP)K}$ is constant and symmetric in $I,J,K$, as required by \eqref{eq:sugracondition}. The field theory condition therefore implies \eqref{eq:sugracondition} for the very special geometry associated with the cubic coefficients $C_{IJK}$.

Conversely, the existence of the constant tensor in \eqref{eq:sugracondition} gives a cubic relation by contraction with the chemical potentials. The independence of the $h_I$ fixes its coefficients from the expansion around the universal saddle. In the field theory notation this gives
\begin{equation}\label{eq:exactcubic}
\frac{N^2\tau_{RR}}4\sum_{I,J,K,A,B,C}C_{IJK}(\tau^{-1})_{IA}(\tau^{-1})_{JB}(\tau^{-1})_{KC}h_Ah_Bh_C
+(J_1-\Lambda)(J_2-\Lambda)=0.
\end{equation}
This equation is cubic in $\Lambda$ and holds to all orders in the non-R charges.

We have thus shown that, for toric quiver gauge theories with generic independent charges, the polynomial $\Phi$ is cubic in $\Lambda$ if and only if the cubic coefficients of the associated very special geometry satisfy \eqref{eq:sugracondition}. In these cases the entropy formula \eqref{eq:entropyquadratic} is exact, with the constraint among the charges determined by the real part of \eqref{eq:exactcubic}.

\section{The degree of the polynomial from the toric diagram}
\label{sec:toricdegree}

In the previous section we have shown that the degree of $\Phi$ is three if and only if the condition \eqref{eq:sugracondition} is satisfied. We now determine the degree of $\Phi$ directly from the geometry of the toric diagram and use this result to identify the diagrams satisfying this condition.

\subsection{The degree for general toric diagrams}

We first consider toric diagrams with $d\geq4$ vertices and no additional points on their sides. As we show in appendix \ref{app:toricdegree}, the maximum degree in this class is
\begin{equation}\label{eq:degmax}
 \max\,\deg_\Lambda\Phi=10d^2-69d+128.
\end{equation}
The geometric corrections to this expression can be obtained from the volume function appearing in $Z$-minimization \cite{Martelli:2005tp,Martelli:2006yb,Butti:2005vn}. Denoting by $b=(b_1,b_2,b_3)$ the Reeb vector and ordering the $v_I$ counterclockwise, we have
\begin{equation}\label{eq:volMSY}
 \operatorname{Vol}(Y_5)(b)=\frac{\pi^3}{b_1}\sum_{I=1}^d
 \frac{\det(v_{I-1},v_I,v_{I+1})}{\det(b,v_{I-1},v_I)\det(b,v_I,v_{I+1})}.
\end{equation}
We keep $b_1$ arbitrary rather than fixing it to three as in $Z$-minimization. Putting the terms over a common denominator, the factor $b_1$ cancels and the volume can be written as
\begin{equation}\label{eq:volNZ}
 \operatorname{Vol}(Y_5)(b)=\pi^3\frac{N_Z(b)}{\prod_{I=1}^d\det(b,v_I,v_{I+1})}.
\end{equation}
The numerator $N_Z(b)$ is homogeneous of degree $d-3$ and vanishes at the intersections of the lines containing nonadjacent sides of the diagram.

The Reeb vector associated with the chemical potentials is proportional to $\sum_Iv_I\Delta_I$, as discussed in appendix \ref{app:toricdegree}. For $\sum_I\Delta_I\neq0$, \eqref{eq:reconstruct-potentials} gives
\[
 b=b_1\frac{\sum_Iv_I\partial_{Q_I}\Phi}{\sum_J\partial_{Q_J}\Phi}.
\]

Keeping $Q_I$ fixed, we study the behavior at large $\Lambda$ of the values of the right-hand side of \eqref{dpa}. The $h_I$ have the same leading behavior in this limit and, as shown in appendix \ref{app:toricdegree}, the leading solutions are related to the extremization of the volume function at fixed $b_1$. Unlike in $Z$-minimization, here we allow complex values of the Reeb vector and do not restrict it to the Reeb cone.\footnote{The homogeneous combination $b_1^3\operatorname{Vol}(Y_5)(b)$ appearing in our calculation has an analogue in the gravitational on-shell action obtained by equivariant localization in five-dimensional minimal gauged supergravity, see (4.35) of \cite{Colombo:2025ihp}. In their construction the Sasakian volume refers to an effective compact geometry associated with the five-dimensional Euclidean solution, whereas here $Y_5$ is the internal manifold. It would be interesting to understand whether this analogy admits a more direct physical interpretation.}

For solutions approaching a nondegenerate critical point at which the volume function is finite and nonvanishing, the stationarity of \eqref{eq:exact-flambda} implies that the first-order variation of the ratios of the chemical potentials does not contribute to the coefficient of $\Lambda^2$. Using \eqref{eq:appc-volume-ext}, we obtain
\[
\begin{aligned}
 \frac{(\sum_Ih_I\Delta_I)^2}{9\omega_1\omega_2}
 ={}&-\frac{2b_1^3\operatorname{Vol}(Y_5)(b)}{27\pi^3N^2}\\
 &\times\left(\Lambda^3+3\Lambda^2\frac{\sum_IQ_I\Delta_I}{\sum_J\Delta_J}\right)+O(\Lambda),
\end{aligned}
\]
where the volume and the ratios of the chemical potentials on the right-hand side are evaluated at the limiting solution. These coefficients refer to the expansion of a single value of the right-hand side of \eqref{dpa}, not to the polynomial $\Phi$. Distinct critical Reeb vectors giving the same volume can thus be distinguished by the coefficient of $\Lambda^2$ for generic electric charges.

We denote by $r$ the number of distinct values of the right-hand side of \eqref{dpa} for generic fixed $h_I$, and by $n$ the number of these values proportional to $\Lambda^3$ at large $\Lambda$. The remaining values contribute two powers each through $(J_1-\Lambda)(J_2-\Lambda)$, so that
\begin{equation}\label{eq:degree-rn}
 \deg_\Lambda\Phi=2r+n .
\end{equation}
The integer $n$ counts the solutions of the complex equations extremizing the volume at fixed $b_1$, away from its zeros and poles, with their multiplicities.

The same volume function also enters the computation of $r$. At fixed $\sum_Iv_I\Delta_I$, the numerator of \eqref{se} is quadratic in the baryonic chemical potentials. As shown in appendix \ref{app:toricdegree}, the corresponding linear equations become degenerate precisely where the numerator of \eqref{eq:volNZ} vanishes.

The homogeneity of $N_Z$ allows us to regard its zero locus as a curve in the projective plane of Reeb vectors. The usual choice $b_1=3$ selects an affine chart of this plane, and $b_1=0$ defines its line at infinity. We denote by $p_\parallel$ the number of pairs of parallel sides of the toric diagram, and by $c_\infty$ the Euler characteristic of the intersection of $N_Z(b)=0$ with $b_1=0$. Thus $c_\infty$ counts the distinct points of this intersection if it is finite, and equals two if the curve contains the line $b_1=0$.

We denote by $\mu$ the sum of the Milnor numbers of the singular points of the curve $N_Z(b)=0$. The Milnor number is the multiplicity of the common zero of the two first derivatives of a local equation of the curve \cite{Milnor1968}. For an ordinary double point it is one. The count of the critical points of the volume in \eqref{eq:appc-n-topology} gives
\begin{equation}\label{eq:n-general}
 n=2d^2-12d+19-\mu-2p_\parallel+c_\infty.
\end{equation}

Both counts involve the region of the projective Reeb plane where the volume is finite and nonzero. The computation of $r$ also involves the charge-dependent curves \eqref{eq:appc-curve-h} and \eqref{eq:appc-curve-baryonic}, illustrated for $dP_2$ in Figure~\ref{fig:appc-dp2}. For $d=4$ the second curve is absent. As shown in appendix \ref{app:toricdegree}, the contribution of the common region cancels in $r-n$, explaining why the singularities of $N_Z(b)=0$ enter the two counts with the same coefficient. From \eqref{eq:appc-affine-difference} and \eqref{eq:n-general} we obtain
\begin{equation}\label{eq:r-general}
 \begin{aligned}
 r-n&=2(d-4)(d-5)+d-3+2p_\parallel-c_\infty,\\
 r&=4d^2-29d+56-\mu.
 \end{aligned}
\end{equation}
Combining \eqref{eq:degree-rn}--\eqref{eq:r-general} we find
\begin{equation}\label{eq:degree-vertices}
 \deg_\Lambda\Phi=10d^2-70d+131-3\mu-2p_\parallel+c_\infty.
\end{equation}
The maximum in \eqref{eq:degmax} is reached when the curve is nonsingular, there are no parallel sides and the curve meets the line at infinity at $d-3$ distinct points. These conditions can be realized for every $d$ by toric diagrams with no additional points on their sides.\footnote{Generic affine smoothness follows from \cite{Telen:2025ajb}. For every $d$, the minimum of the normalized Sasakian volume can have algebraic degree $2d^2-11d+16$ for a diagram with primitive sides \cite{Qu:2026tlv}. Each algebraic conjugate of the minimum is a critical value of the volume, so the count in \eqref{eq:n-general} attains its maximum for this diagram.}

We now consider toric Calabi--Yau cones with non-isolated singularities associated with additional lattice points on the perimeter of the toric diagram. The volume in \eqref{eq:volNZ} is unchanged, so $n$ is still given by \eqref{eq:n-general} with $d$ equal to the number of vertices. For generic charges, the baryonic equations \eqref{eq:appc-collinear-eq} reduce the additional chemical potentials on each side to a single independent combination. The change in $r$ depends on the sides with additional chemical potentials, not on their number on each side.

Let us summarize the geometric quantities entering the degree formula:
\begin{itemize}
\setlength{\itemsep}{2pt}
\setlength{\parskip}{0pt}
\item $d_v$: number of vertices of the toric diagram.
\item $k$: number of sides with chemical potentials included for non-vertex points.
\item $\nu$: number of vertices at which two such sides meet.
\item $\mu$: sum of the Milnor numbers of the singular points of the curve $N_Z(b)=0$ defined in \eqref{eq:volNZ}, as discussed before \eqref{eq:n-general}.
\item $p_\parallel$: number of pairs of parallel lines containing the sides of the toric diagram.
\item $c_\infty$: number of distinct points of intersection of $N_Z(b)=0$ with $b_1=0$, or two if the curve contains the line $b_1=0$, as discussed before \eqref{eq:n-general}.
\end{itemize}
The last three quantities are computed from the polygon defined by its vertices alone.

Each vertex $w_I$ counted by $\nu$ gives rise to a simple pole at $\Lambda=-Q_I$ in one of the values of the right-hand side of \eqref{dpa}. These are the only poles at finite $\Lambda$, as shown in appendix \ref{app:toricdegree}. Clearing the corresponding denominators increases the degree by $\nu$, so that \eqref{eq:degree-rn} becomes $\deg_\Lambda\Phi=2r+n+\nu$.

For $d_v+k\geq4$, the generalization of \eqref{eq:degree-vertices} is
\begin{equation}\label{eq:degree-general}
 \deg_\Lambda\Phi=10d_v^2-70d_v+131+8k(d_v-4)+9\nu-3\mu-2p_\parallel+c_\infty .
\end{equation}
Table \ref{tab:toricdegrees} lists examples whose degrees are also computed in the ancillary Mathematica notebook.

\begin{table}[htbp]
\centering
\small
\setlength{\tabcolsep}{5pt}
\begin{tabular}{lrrrrrrr}
\hline
Toric diagram & $d_v$ & $k$ & $\nu$ & $\mu$ & $p_\parallel$ & $c_\infty$ & $\deg_\Lambda\Phi$ \\
\hline
Generic $L^{p,q,r}$ &4&0&0&0&0&1&12\\
$Y^{p,0}$ &4&0&0&0&2&2&9\\
$L^{1,b,1}$, $b>1$ &4&1&0&0&1&1&10\\
$L^{a,b,a}$, $b>a>1$ &4&2&0&0&1&1&10\\
$L^{a,a,a}$, $a>1$ &4&2&0&0&2&2&9\\
Generic $X^{p,q}$ &5&0&0&0&0&2&33\\
$dP_2$ &5&0&0&0&1&1&30\\
$dP_3$ &6&0&0&2&3&2&61\\
$\mathbb C^3/(\mathbb Z_2\times\mathbb Z_2)$ &3&3&3&0&0&0&14\\
Octagon &8&0&0&4&4&2&193\\
Decagon (vertices only) &10&0&0&6&5&2&405\\
Decagon (full perimeter) &10&4&2&6&5&2&615\\
\hline
\end{tabular}
\caption{The degree of $\Phi$ and the geometric quantities in \eqref{eq:degree-general}. In each row, $d_v$ counts the vertices, while $k$ counts the sides for which the charges associated with additional perimeter points are included.}
\label{tab:toricdegrees}
\end{table}

The generic quadrilateral and pentagon, realized for generic values of the parameters of $L^{p,q,r}$ and $X^{p,q}$ \cite{Hanany:2005hq}, respectively, saturate the bound \eqref{eq:degmax}. The $Y^{p,0}$ family, which includes the conifold and $F_0$, is instead described by parallelograms. In this case $N_Z(b)$ is proportional to $b_1$, giving degree nine. The diagrams of the $L^{a,b,a}$ family with $0<a<b$ are trapezoids and have degree ten, including the SPP corresponding to $L^{1,2,1}$. Although $k$ differs for $a=1$ and $a>1$, its coefficient in \eqref{eq:degree-general} vanishes for quadrilaterals. For $a=b$ the diagrams are parallelograms and the degree is nine.

For $dP_2$, the toric diagram (4.1) has five vertices and no additional perimeter points, so that $d_v=5$ and $k=\nu=0$. As illustrated in figure \ref{fig:appc-dp2}, the curve $N_Z(b)=0$ is a smooth conic, giving $\mu=0$, and is tangent to the line at infinity at the point where the two parallel lines meet, giving $p_\parallel=c_\infty=1$. Equation \eqref{eq:degree-general} then gives degree 30 instead of the maximum degree 33, in agreement with \eqref{dp30}. For $dP_3$ the numerator factorizes into $b_1$ and a smooth conic intersecting the line $b_1=0$ at two distinct points. The resulting two ordinary double points, together with the three pairs of parallel sides, reduce the maximum from 74 to 61.

A similar situation occurs for the octagon studied in \cite{Argurio:2020dkg}. The numerator factorizes into $b_1$ and a smooth quartic with four transverse intersections, and the diagram has four pairs of parallel sides. The degree is 193 instead of the generic maximum of 216.

\begin{figure}[htbp]
\centering
\includegraphics[width=0.36\textwidth]{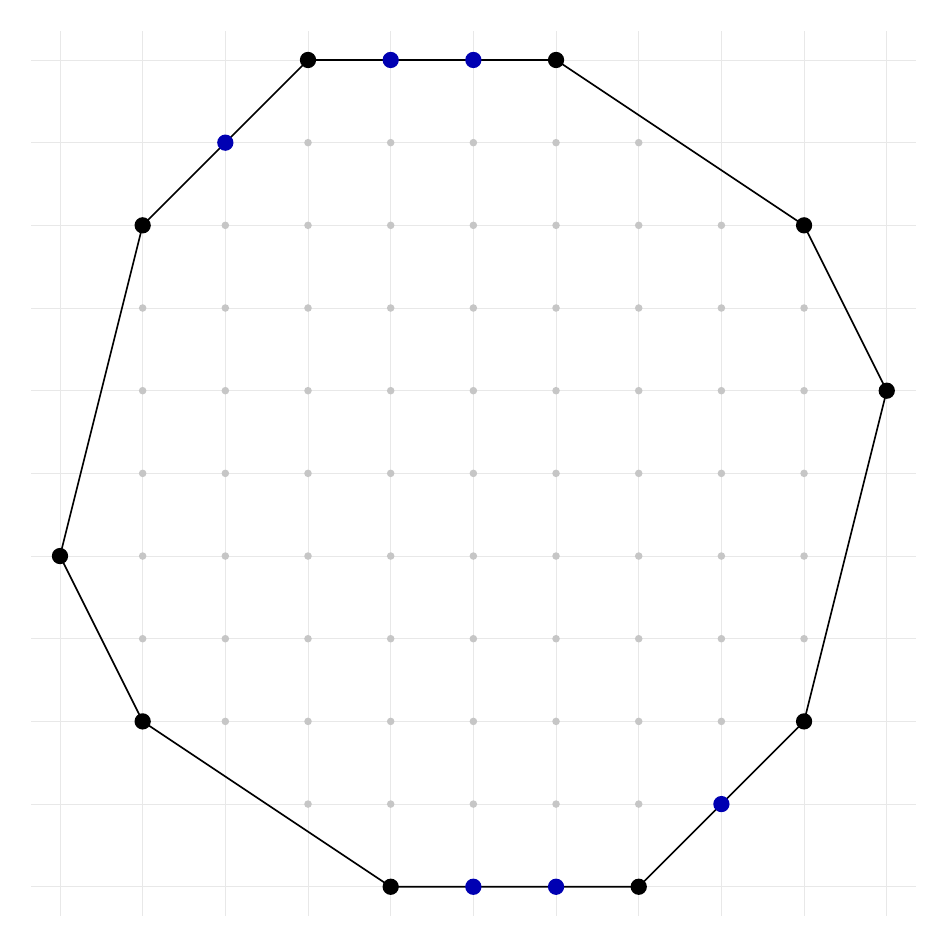}
\caption{The decagon in table \ref{tab:toricdegrees}. The ten vertices are in black, the six additional perimeter points in blue and the internal points in gray.}
\label{fig:decagon}
\end{figure}

As a further example, we consider the centrally symmetric decagon in figure \ref{fig:decagon}. The numerator factorizes into $b_1$ and a smooth sextic, giving six ordinary double points, and the diagram has five pairs of parallel sides. Considering only the vertices gives degree 405, while including all the points on the perimeter gives $k=4$, $\nu=2$ and degree 615. We have independently checked both values by algebraic elimination without expanding $\Phi$.

\subsection{Toric diagrams and symmetric spaces}

We can now use \eqref{eq:degree-general} to identify all toric diagrams for which the equation for $\Lambda$ is cubic. For $d_v\geq4$, the nonnegativity of the degree of the polar map of the curve $N_Z(b)=0$ implies $\mu\leq(d_v-4)^2$ \cite{DimcaPapadima}. Convexity also implies $2p_\parallel\leq d_v$, since at most two sides can be parallel to a given direction. The contributions proportional to $k$, $\nu$ and $c_\infty$ are nonnegative, so that
\begin{equation}\label{eq:deg-lower}
 \deg_\Lambda\Phi\geq7d_v^2-47d_v+83\geq7 .
\end{equation}
The only remaining possibility is a triangular diagram. Here $N_Z$ is constant, and $\mu$, $p_\parallel$ and $c_\infty$ vanish. Equation \eqref{eq:degree-general} gives degree three if only one side contains additional points, as in the case without additional points discussed in section \ref{sec:legendre}. If two or three sides contain additional points, the degree is four or fourteen, respectively.

For a triangular diagram with additional perimeter points on the sides $(1,2)$ and $(3,1)$, the reduction described in \eqref{eq:appc-shift-endpoints}--\eqref{eq:appc-side-charge} gives
\[
\begin{aligned}
 &\left(h_1h_2-\frac{Q_{12}^{\,2}}4\right)
 \left(h_1h_3-\frac{Q_{31}^{\,2}}4\right)\\
 &\qquad+\frac{N^2}{2}C_{123}h_1(J_1-\Lambda)(J_2-\Lambda)=0,
\end{aligned}
\]
where $Q_{12}^{\,2}$ and $Q_{31}^{\,2}$ are given by \eqref{eq:appc-side-charge}. If one of the two sides contains no additional perimeter points, the factor $h_1$ cancels and the equation reduces to a cubic.

Thus the equation for $\Lambda$ is cubic if and only if the toric diagram is triangular and all additional perimeter points lie on the same side. Including all the lattice points on the perimeter, this condition selects the orbifolds
\begin{equation}\label{eq:orbifoldcubic}
\mathbb C^3/\mathbb Z_n(1,a,-1-a),
\qquad \gcd(a,n)=1\quad\text{or}\quad\gcd(a+1,n)=1,
\end{equation}
which include $Y^{p,p}$ for $a=1$ and $n=2p$, and $L^{0,b,0}$ for $a=0$ and $n=b$.

The $Y^{p,p}$ and $L^{0,b,0}$ families studied in \cite{Amariti:2019mgp} satisfy \eqref{eq:fieldcondition}. In that work the symmetric space condition was tested by contracting the indices of the field theory coefficients $C_{IJK}$ with $\delta_{IJ}$, following the supergravity conventions of \cite{Kunduri:2006ek}. However, the identification of the numerical components of $\widetilde C^{IJK}$ and $\widetilde C_{IJK}$ in these conventions relies on a particular choice of basis.

The basis associated with the external points of the toric diagram does not generally provide this normalization. Equation \eqref{eq:fieldcondition}, instead, expresses the symmetric space condition through the inverse of the current two-point function matrix in the original field theory basis. This explains why the cubic entropy equation was obtained in \cite{Amariti:2019mgp} even though the identity (6.1) of that reference was not satisfied.

\section{Conclusions}
\label{sec:conclusions}
In this paper we have studied the Legendre transform of the entropy function for four-dimensional toric quiver gauge theories. We have obtained exact relations between the conserved charges and the Lagrange multiplier $\Lambda$ enforcing the constraint imposed by supersymmetry on the chemical potentials. After deriving these relations for the $L^{p,q,r}$ family, we have developed a general strategy for toric diagrams with an increasing number of external vertices, with the aid of the explicit example of $dP_2$. A general expression for the degree of this polynomial emerges from the relation between the entropy function and the Sasakian volume function. The degree depends on the number of vertices, on the distribution of the additional perimeter points and on the geometry of the curve defined by the numerator of the volume function.

By expanding the extremization equations around the configuration with vanishing non-R charges, we recover at zeroth order the entropy of the dual universal black hole and express the quadratic correction to $\mathcal S^2$ in the mesonic and baryonic charges for general toric quiver gauge theories with the aid of the relation between the toric diagram and the triangle anomalies. The correction to $\mathcal S^2$, as well as the corresponding correction to the nonlinear constraint among the charges, is determined by the coefficients $\tau_{\alpha\beta}$ of the two-point functions of the conserved currents. For generic independent charges, we have shown that the algebraic condition \eqref{eq:sugracondition} for symmetric very special geometry is both necessary and sufficient for the equation for $\Lambda$ to be cubic. In these cases the expression for $\mathcal S^2$ is exact. We have classified all the toric diagrams for which this occurs.

The gravitational counterparts of these coefficients are related to the gauge kinetic matrix evaluated in the supersymmetric AdS$_5$ vacuum \cite{Tachikawa:2005tq,Barnes:2005bw}. It would be interesting to further investigate this relation in view of the recent results on equivariant localization of the supersymmetric on-shell action \cite{Cassani:2026teb}, and to understand whether the continuation of our solution to finite non-R charges can be realized in terms of regular black-hole geometries.

\section*{Acknowledgments}

We are grateful to Alberto Zaffaroni for discussions. The work of A.A. has been partially supported by the Italian Ministero dell’Istruzione, Università e Ricerca (MIUR) and by the Istituto Nazionale di Fisica Nucleare (INFN) through the “Gauge Theories, Strings, Supergravity” (GSS) research project.

Generative AI tools developed by OpenAI and Anthropic were used to assist with coding and the preparation of figures, and to double-check the calculations. The authors take full responsibility for the content of this work.

\appendix
\section{Existence and degree of the polynomial in \texorpdfstring{$\Lambda$}{Lambda}}
\label{app:degree}

At fixed and nonvanishing $\omega_1\omega_2$, the homogeneity of \eqref{dpq} implies
\begin{equation}
 \sum_I\Delta_I\,dh_I=2\sum_Ih_I\,d\Delta_I .
\end{equation}
The differential of the right-hand side of \eqref{dpa} is therefore
\begin{equation}\label{eq:degree-diff}
d\left(\frac{(\sum_I h_I\Delta_I)^2}{9\omega_1\omega_2}\right)
=\frac{\sum_Ih_I\Delta_I}{3\omega_1\omega_2}\sum_J\Delta_J\,dh_J .
\end{equation}
It is a linear combination of the differentials of the $h_I$ and therefore does not increase the generic rank of the matrix of first derivatives. Hence the right-hand side of \eqref{dpa} satisfies a polynomial relation with coefficients polynomial in the $h_I$, which by homogeneity takes the form \eqref{general}.

If \eqref{general} factorizes, substituting \eqref{dpq} and \eqref{dpa} requires at least one factor to vanish identically. This factor must depend on $(J_1-\Lambda)(J_2-\Lambda)$, because the $h_I$ are independent as discussed in section 5.1. We can therefore choose an irreducible polynomial relation whose coefficients have no common factor.

For $J_1\neq\Lambda$, the substitutions $h_I=Q_I+\Lambda$ and $(J_1-\Lambda)(J_2-\Lambda)$ for the argument of this polynomial are invertible changes of variables at fixed $J_1$ and $\Lambda$. Moreover, $J_1-\Lambda$ cannot divide the polynomial, because its coefficient independent of the product is nonvanishing. The polynomial $\Phi$ is therefore irreducible in the conserved charges and $\Lambda$.

After substituting $h_I=Q_I+\Lambda$, each term in \eqref{general} has total degree $m-k$ in the charges and $\Lambda$. Terms with the same highest power of $\Lambda$ have coefficients of different homogeneous degrees in the conserved charges and cannot cancel identically. The degree of $\Phi$ is thus the largest of the degrees of the individual terms.

We now consider the branch connected to the universal saddle at fixed non-R charges and large $\Lambda$. The right-hand side of \eqref{dpa} grows as $\Lambda^3$, as follows from \eqref{eq:universal} and \eqref{eq:ufirst}. For the relation to vanish, at least one term with smaller $k$ must grow at least as fast as the term with the largest $k$. After substituting the product $(J_1-\Lambda)(J_2-\Lambda)$, each term has degree at least $2k$ in $\Lambda$. If $\Phi$ has degree three, it must therefore be linear in this product.

The ratio $-p_m/p_{m-3}$ grows as $\Lambda^3$ on the universal branch. The degree of $p_m$ in $\Lambda$ is at most three, so $p_{m-3}$ must be independent of $\Lambda$, and is thus a homogeneous polynomial in the non-R charges alone. The local solution discussed in section 5.1 ensures that the ratio is analytic around $F_\alpha=0$ at fixed nonvanishing $Q_R+2\Lambda$. Homogeneity then requires $p_{m-3}$ to divide each homogeneous component of $p_m$ in the non-R charges. The coefficients have no common factor, so $p_{m-3}$ is constant and $m=3$.

We have thus shown that if $\Phi$ is cubic in $\Lambda$, the right-hand side of \eqref{dpa} is a homogeneous cubic polynomial in the $h_I$.

\section{The symmetric space condition}\label{app:symmetric}

The stationarity of the first term of \eqref{eq:exact-flambda} implies that its expansion at cubic and quartic order in the non-R charges requires the solution for $\Delta_\alpha$ only up to first and second order, respectively. Using \eqref{eq:ufirst}, at cubic order we obtain
\begin{equation}\label{eq:cubic-expansion}
\begin{aligned}
&\frac{8}{3\tau_{RR}}\left(\frac{Q_R}{2}+\Lambda\right)^3+(J_1-\Lambda)(J_2-\Lambda)-\left(\frac{Q_R}{2}+\Lambda\right)\sum_{\alpha,\beta}F_\alpha(\tau^{-1})_{\alpha\beta}F_\beta\\
&\qquad+\frac{N^2\tau_{RR}}4\sum_{\alpha,\ldots,\zeta} C_{\alpha\beta\gamma}(\tau^{-1})_{\alpha\delta}(\tau^{-1})_{\beta\epsilon}(\tau^{-1})_{\gamma\zeta}F_\delta F_\epsilon F_\zeta+\ldots=0.
\end{aligned}
\end{equation}
At second order the only additional term in \eqref{eq:urecursion} is the quadratic term in $\Delta_\alpha$ on the left-hand side. Including the corresponding correction to $\Delta_\alpha$ in \eqref{eq:exact-flambda}, the fourth-order contribution is the difference between the two sides of \eqref{eq:quarticcondition}, multiplied by $(Q_R+2\Lambda)^3/(4\tau_{RR}^3\Delta_R^4)$, with $\Delta_\alpha$ evaluated at first order in \eqref{eq:ufirst}. Its vanishing for arbitrary non-R charges therefore requires \eqref{eq:quarticcondition}.

To derive the symmetric space condition, we set the constant coefficient $p_0$ of the product in \eqref{general} to one and differentiate $p_3$ with respect to $h_I$. Using \eqref{eq:degree-diff} and \eqref{dpq}, we obtain
\begin{equation}\label{eq:app-p3der}
 \frac{\partial p_3}{\partial h_I}=\frac{N^2}{12(\omega_1\omega_2)^2}\Delta_I\sum_{J,K,L}C_{JKL}\Delta_J\Delta_K\Delta_L.
\end{equation}
Substituting \eqref{dpq} into the derivative of the cubic polynomial in \eqref{eq:exactcubic} and comparing the coefficients of the four chemical potentials, we recover \eqref{eq:fieldcondition}. Contracting this condition with $\tau_{IJ}$ gives \eqref{eq:fullcondition}.

Conversely, contracting \eqref{eq:fieldcondition} with $h_I\Delta_L\Delta_M\Delta_N\Delta_P$ and using \eqref{dpq} and \eqref{dpa} recovers \eqref{eq:exactcubic}.

\section{The degree of the polynomial from the toric diagram}
\label{app:toricdegree}

In this appendix we derive \eqref{eq:degree-general}. Each of the $r$ distinct values of the right-hand side of \eqref{dpa} gives one factor of the polynomial relation. We show that at large $\Lambda$, $n$ of these factors grow as $\Lambda^3$ and the remaining $r-n$ as $\Lambda^2$. Clearing the denominators associated with the $\nu$ simple poles at finite $\Lambda$, we obtain
\[
 \deg_\Lambda\Phi=3n+2(r-n)+\nu=2r+n+\nu.
\]
The problem therefore reduces to computing these three integers from the toric diagram.

In section \ref{appc:baryonic-reduction} we use the vanishing of the cubic baryonic anomalies to solve the extremization equations along the baryonic directions and express the remaining problem in terms of the Reeb vector and the master volume. In section \ref{appc:perimeter-points} we extend this construction to diagrams with additional lattice points on their perimeter.

In section \ref{appc:reeb-curves} we identify the curves in the projective Reeb plane that enter the computation of both $r$ and $n$. We then show in section \ref{appc:count-n} that $n$ counts the critical points of the complexified Sasakian volume function, with their multiplicities.

The computation of $r$ gives rise to a contribution common to the computation of $n$. In section \ref{appc:count-r} we exploit this observation to compute directly the difference $r-n$, without analyzing again the singularities of $N_Z(b)=0$.

Finally, in section \ref{appc:finite-poles} we study the poles at finite $\Lambda$ and show that precisely one simple pole occurs for each vertex shared by two sides containing additional perimeter points.

Throughout the derivation we use $dP_2$ to illustrate the various steps and discuss further examples when considering diagrams with additional perimeter points.

\subsection{Baryonic reduction and the master volume}\label{appc:baryonic-reduction}

In the following equations we consider only the vertices of the toric diagram. In \eqref{eq:flbasis} we choose a basis in which the indices $\alpha\in\mathcal B$ label the $d_v-3$ baryonic symmetries, satisfying $\sum_I f_{\alpha I}v_I=0$. The combination $\sum_Iv_I\Delta_I$ therefore depends only on the R-symmetry and the two mesonic chemical potentials and, up to an overall normalization, defines the Reeb vector $b$.

The vanishing of the cubic anomalies among baryonic symmetries \cite{Butti:2005vn} implies that, at fixed mesonic chemical potentials and $\omega_{1,2}$, $S_E$ is quadratic in the chemical potentials associated with the baryonic symmetries. The corresponding extremization equations are linear in these chemical potentials, with the baryonic charges $F_\alpha$ entering only on their right-hand side.

Using \eqref{detC}, the cyclic ordering of the vertices and $\sum_Iv_I\Delta_I=(\sum_I\Delta_I/b_1)b$, we can write \cite{Kato:2006vx}
\begin{equation}\label{eq:appc-area}
 \sum_{I,J,K}C_{IJK}\Delta_I\Delta_J\Delta_K
 =\frac{6\sum_I\Delta_I}{b_1}\sum_{J<K}\det(b,v_J,v_K)\Delta_J\Delta_K .
\end{equation}
The equality follows by expanding the determinant after substituting $\sum_Iv_I\Delta_I$ for its first argument. At $b_1=0$ the ratio $\sum_I\Delta_I/b_1$ is understood as the proportionality coefficient between $\sum_Iv_I\Delta_I$ and $b$.

The quadratic form in \eqref{eq:appc-area} is defined on the $(d_v-2)$-dimensional space of chemical potentials satisfying $\sum_Iv_I\Delta_I\propto b$. Its inverse is proportional to the matrix defining the master volume \cite{Gauntlett:2018dpc,Hosseini:2019use}. Evaluating the master volume at Kähler parameters equal to $h_I$, we obtain
\begin{equation}\label{eq:appc-master}
\begin{aligned}
\frac{\mathcal V(b;\{h_I\})}{(2\pi)^3}
={}&\sum_I\frac{h_Ih_{I+1}}{\det(b,v_I,v_{I+1})}\\
&-\frac12\sum_I\frac{h_I^2\det(b,v_{I-1},v_{I+1})}
{\det(b,v_{I-1},v_I)\det(b,v_I,v_{I+1})}.
\end{aligned}
\end{equation}
The same expression for the master volume has been derived by equivariant localization in \cite{Colombo:2025ihp}, see (2.86) therein. The choice of Kähler parameters follows from evaluating the inverse of the quadratic form in \eqref{eq:appc-area} on the coefficients $h_I$.\footnote{The relation can be verified by extremizing $\sum_{J<K}\det(b,v_J,v_K)\Delta_J\Delta_K-\sum_Ih_I\Delta_I$ at fixed $b$, on the space $\sum_Iv_I\Delta_I\propto b$. When all the determinants in the denominator of \eqref{eq:appc-master} are nonzero, we may choose $h_1=h_{d_v}=0$. The solution is $\Delta_I=\frac{1}{2(2\pi)^3}\frac{\partial\mathcal V(b;\{h_J\})}{\partial h_I}$, with the derivative taken before setting $h_1=h_{d_v}=0$. Substituting it into the linear equations and using \eqref{eq:appc-det-identity} reproduces the $h_I$ in this choice, while $\sum_Iv_I\Delta_I\propto b$.} The $h_I$ need not specify a positive transverse Kähler class. Here \eqref{eq:appc-master} is used as a rational function of the complex parameters.

The redundancy of the Kähler parameters allows us to set the first two to zero. The determinant of the resulting matrix is proportional to
\begin{equation}\label{eq:appc-master-det}
 \frac{\det(b,v_1,v_2)}{\prod_{I=2}^{d_v}\det(b,v_I,v_{I+1})}.
\end{equation}
The determinant can be computed recursively using the identity \cite{Hosseini:2019use}
\begin{equation}\label{eq:appc-det-identity}
\begin{aligned}
 &\det(b,v_I,v_J)\det(b,v_K,v_L)
 -\det(b,v_I,v_K)\det(b,v_J,v_L)\\
 &\qquad+\det(b,v_I,v_L)\det(b,v_J,v_K)=0 .
\end{aligned}
\end{equation}

Inverting the matrix and changing to a basis consisting of the baryonic directions and a vector mapped to $b$ by $\sum_Iv_I\Delta_I$ gives the determinant of the quadratic form in \eqref{eq:appc-area}, up to a nonzero constant. The change of basis supplies the factor $\det(b,v_1,v_2)^2$, because the latter vector can be chosen with its third component equal to $\det(b,v_1,v_2)/\det(v_3,v_1,v_2)$. Thus the determinant is proportional to
\begin{equation}\label{eq:appc-full-det}
 \det(b,v_1,v_2)^2
 \frac{\prod_{I=2}^{d_v}\det(b,v_I,v_{I+1})}{\det(b,v_1,v_2)}
 =\prod_{I=1}^{d_v}\det(b,v_I,v_{I+1}).
\end{equation}
In the basis used in \eqref{eq:appc-full-det}, the last coordinate is $\sum_I\Delta_I/b_1$. Using \eqref{eq:flbasis} and the cofactor formula, we obtain the following determinant from the product of \eqref{eq:appc-full-det} and the master volume \eqref{eq:appc-master}, evaluated with all Kähler parameters equal to $-1/(2b_1)$. For this choice the master volume reduces to \eqref{eq:volMSY} \cite{Gauntlett:2018dpc}, giving
\begin{equation}\label{eq:appc-baryonic-det}
\begin{aligned}
 &\det_{\alpha,\beta\in\mathcal B}\left(\sum_{J<K}\det(b,v_J,v_K)f_{\alpha J}f_{\beta K}\right)\\
 &\qquad\propto\operatorname{Vol}(Y_5)(b)\prod_{I=1}^{d_v}\det(b,v_I,v_{I+1})
 =\pi^3 N_Z(b).
\end{aligned}
\end{equation}
The matrix in \eqref{eq:appc-baryonic-det} is symmetric in $\alpha,\beta$ by $\sum_I f_{\alpha I}v_I=0$. At the Sasaki--Einstein point, the Reeb vector is given by
\[
 b=\frac{3}{2}\sum_I r_Iv_I.
\]
Substituting \eqref{eq:flbasis} into \eqref{eq:appc-area} and comparing the terms quadratic in the baryonic chemical potentials in \eqref{se} and \eqref{eq:serfl}, we obtain
\[
 \tau_{\alpha\beta}
 =-2N^2\sum_{J<K}\det(b,v_J,v_K)f_{\alpha J}f_{\beta K},
 \qquad \alpha,\beta\in\mathcal B.
\]
The baryonic equations thus become degenerate precisely on the curve $N_Z(b)=0$.

\subsection{Diagrams with additional perimeter points}\label{appc:perimeter-points}
We first show that the contribution to the degree depends on which sides contain such points, but not on their number on each side.

For each lattice point $w_I$ in the interior of the side connecting $w_J$ and $w_K$, we write
\begin{equation}\label{eq:appc-interpolation}
 w_I=(1-t_I)w_J+t_Iw_K,
\end{equation}
where the $t_I$ are rational numbers between zero and one. We replace the chemical potentials associated with the endpoints $w_J$ and $w_K$ by
\begin{equation}\label{eq:appc-shift-endpoints}
 \Delta_J+\sum_I(1-t_I)\Delta_I,
 \qquad \Delta_K+\sum_I t_I\Delta_I,
\end{equation}
where the sums run over the additional points on this side. Repeating this procedure for every side leaves unchanged both $\sum_I\Delta_I$ and $\sum_Iv_I\Delta_I$.

Using \eqref{detC}, the difference between the numerator of \eqref{se} for the original diagram and the corresponding numerator obtained by keeping only its vertices, with chemical potentials given by \eqref{eq:appc-shift-endpoints}, is
\begin{equation}\label{eq:appc-compress}
\begin{aligned}
 &\sum_{M,N,P}C_{MNP}\Delta_M\Delta_N\Delta_P
 -\left.\sum_{\substack{M,N,P\\\text{vertices}}}
 C_{MNP}\Delta_M\Delta_N\Delta_P\right|_{\text{\eqref{eq:appc-shift-endpoints}}}\\
 &=-\frac{6\sum_M\Delta_M}{b_1}
 \sum_{\text{sides }(J,K)}\det(b,v_J,v_K)
 \sum_{I,L}\big(\min(t_I,t_L)-t_It_L\big)\Delta_I\Delta_L,
\end{aligned}
\end{equation}
where the last sum runs over the additional points on the side connecting $v_J$ and $v_K$. The factor multiplying a pair of additional chemical potentials follows from comparing the determinant of their interpolated vectors with the interpolation of the absolute determinants in \eqref{detC}. For points on different sides the interpolation is multilinear, so there are no mixed corrections between different sides.

The matrix with entries $\min(t_I,t_L)-t_It_L$ is nondegenerate. Ordering the $m$ additional points on a given side, its determinant, obtained by subtracting consecutive rows, is
\begin{equation}\label{eq:appc-compression-det}
 t_1(1-t_m)\prod_{I=1}^{m-1}(t_{I+1}-t_I),
\end{equation}
which is strictly positive. After the change of variables \eqref{eq:appc-shift-endpoints}, the combinations of charges conjugate to the additional chemical potentials are
\begin{equation}\label{eq:appc-collinear-charge}
 h_I-(1-t_I)h_J-t_Ih_K=Q_I-(1-t_I)Q_J-t_IQ_K.
\end{equation}
Using \eqref{dpq} and \eqref{eq:appc-compress}, their equations become
\begin{equation}\label{eq:appc-collinear-eq}
\begin{aligned}
 Q_I-(1-t_I)Q_J-t_IQ_K={}&\frac{N^2\sum_M\Delta_M}{b_1\omega_1\omega_2}
 \det(b,v_J,v_K)\\
 &\times\sum_L\big(\min(t_I,t_L)-t_It_L\big)\Delta_L.
\end{aligned}
\end{equation}
A linear transformation among the additional chemical potentials brings the quadratic form in \eqref{eq:appc-compress} to a sum of squares. For generic charges, a further orthogonal transformation aligns the charge vector in \eqref{eq:appc-collinear-charge} along a single direction. All other transformed chemical potentials then vanish by \eqref{eq:appc-collinear-eq}. The problem reduces to one additional baryonic direction for each of the $k$ sides containing additional points, without changing the relation between the angular momenta and the electric charges. No change of the physical toric diagram is implied. Denote the square of the remaining charge on the side $(J,K)$ by
\begin{equation}\label{eq:appc-side-charge}
 Q_{JK}^{\,2}=\sum_{\substack{I,L\\\text{consecutive on }(J,K)}}
 \frac{(Q_L-Q_I)^2}{t_L-t_I}-(Q_K-Q_J)^2,
\end{equation}
where $t_J=0$, $t_K=1$ and the consecutive pairs are ordered from $w_J$ to $w_K$, including the two endpoints. This expression follows from inverting the matrix in \eqref{eq:appc-compression-det}: its inverse quadratic form is the sum of the squares of the differences of the combinations in \eqref{eq:appc-collinear-charge}, divided by the differences of $t$ for consecutive points, with zero endpoint values. The effective charge is not independent of the original $Q_I$. For generic charges it is nonzero, and \eqref{eq:appc-collinear-eq} excludes $\det(b,v_J,v_K)=0$ for the original solutions at generic $h_I$. The linear transformations depend only on the $t_I$ and on the charge combinations in \eqref{eq:appc-collinear-charge}, and are independent of $b$ and $\Lambda$. The original chemical potentials can therefore be reconstructed from the reduced ones along each branch. The reduction preserves the values of the right-hand side of \eqref{dpa}, including the orders of their zeros and poles.

For the SPP, the side connecting $w_3$ and $w_1$ contains the midpoint $w_5$, and \eqref{eq:appc-side-charge} reduces to $(2Q_5-Q_3-Q_1)^2$. In $L^{1,3,1}$ the points $w_5$ and $w_6$ divide the corresponding side into three equal segments. Equation \eqref{eq:appc-side-charge} gives
\begin{equation}\label{eq:appc-L131-charge}
 Q_{31}^2=3\big((Q_5-Q_3)^2+(Q_6-Q_5)^2+(Q_1-Q_6)^2\big)-(Q_1-Q_3)^2.
\end{equation}
In both cases the charges associated with the additional perimeter points enter the calculation through just one combination.

After this reduction, the quadratic form in \eqref{eq:appc-area} is defined on a space of dimension $d_v+k-2$. Equation \eqref{eq:appc-compress} shows that the determinants in \eqref{eq:appc-full-det} and \eqref{eq:appc-baryonic-det} each acquire one additional factor $\det(b,v_J,v_K)$ for every side containing additional points. The curve $N_Z(b)=0$ is unchanged, as the $k$ additional baryonic directions do not modify the Sasakian volume.

The inverse quadratic form of the reduced problem, evaluated on the charges with the normalization in \eqref{eq:appc-master}, receives one contribution
\begin{equation}\label{eq:appc-correction-inverse}
 -\frac{Q_{JK}^{\,2}}{2\det(b,v_J,v_K)}
\end{equation}
for each side containing additional points.

We now study the intersections of the curve $N_Z(b)=0$ with the lines containing the sides of the toric diagram. Convexity ensures that no more than two such lines pass through the same point in the projective Reeb plane. Restricting \eqref{eq:volNZ} to one of these lines gives
\begin{equation}\label{eq:appc-side}
\begin{aligned}
 N_Z(b)\big|_{\det(b,v_I,v_{I+1})=0}
 ={}&\det(v_{I-1},v_I,v_{I+1})\det(v_I,v_{I+1},v_{I+2})\\
 &\times\prod_{J\notin\{I-1,I,I+1\}}\det(b,v_J,v_{J+1}).
\end{aligned}
\end{equation}
The curve intersects each line at its intersections with the $d_v-3$ lines containing sides that do not share a vertex with it. These intersections are simple, so the curve is smooth there and has no repeated components.

\subsection{Curves in the Reeb plane}\label{appc:reeb-curves}
The case with three vertices and no additional points is described directly by \eqref{dpq} and \eqref{dpa}, with $r=n=1$. In the following we take $d_v+k\geq4$ and consider generic electric charges. Besides $N_Z(b)=0$, two curves depending on the charges will enter the computation of $r$. The first is obtained from \eqref{eq:appc-master} and \eqref{eq:appc-correction-inverse} by clearing the denominators,
\begin{equation}\label{eq:appc-curve-h}
 \frac{\mathcal V(b;\{h_I\})}{(2\pi)^3}\prod_I\det(b,v_I,v_{I+1})=0,
\end{equation}
where the product runs over the sides of the polygon defined by its vertices. Here and below the evaluation of $\mathcal V$ includes the contributions in \eqref{eq:appc-correction-inverse} when there are additional perimeter points. The polynomial in \eqref{eq:appc-curve-h} has degree $d_v-1$. The second curve is defined by the restriction of the form in \eqref{eq:appc-area} to the baryonic chemical potentials satisfying $\sum_I h_I\Delta_I=0$,
\begin{equation}\label{eq:appc-curve-baryonic}
 \det\left(\left.\sum_{J<K}\det(b,v_J,v_K)\Delta_J\Delta_K
 \right|_{\substack{\sum_I v_I\Delta_I=0\\\sum_I h_I\Delta_I=0}}\right)=0.
\end{equation}
The determinant is taken in a fixed basis of this subspace of the reduced problem. Its degree is $d_v+k-4$, and the curve is absent when $d_v+k=4$.

\begin{figure}[htbp]
 \centering
 \includegraphics[width=0.79\textwidth,height=0.76\textheight,keepaspectratio]{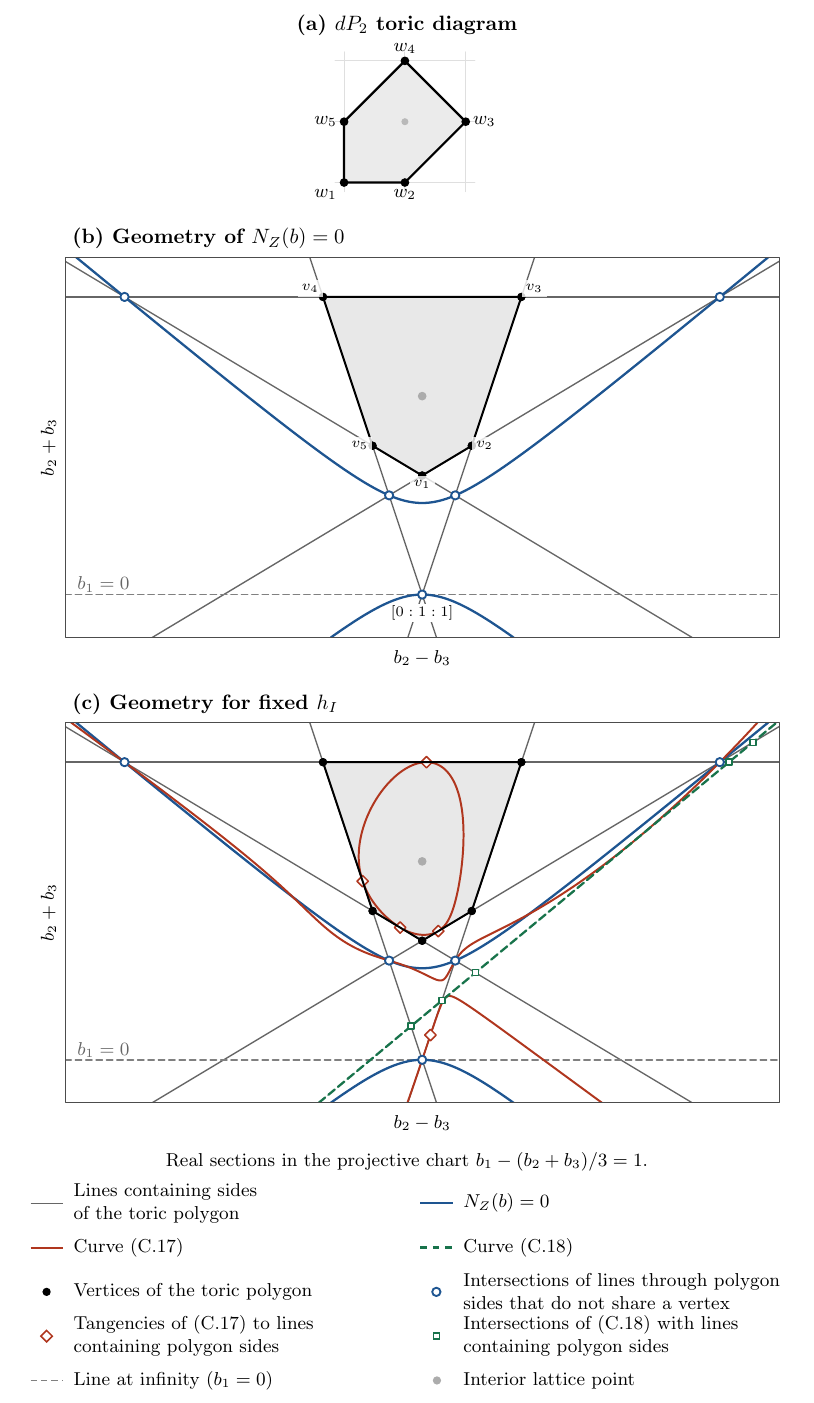}
 \caption{The toric diagram of $dP_2$ and the real sections of the curves in the projective Reeb plane, in the coordinates $b_1-(b_2+b_3)/3=1$. The vertices $w_I$ of the diagram are represented by the projective points $v_I=(1,w_I)$; the gray point is the interior lattice point. The blue curve is $N_Z(b)=0$. The white circles identify the intersections of the lines containing sides that do not share a vertex. The conic is tangent to $b_1=0$ at the projective point $[0:1:1]$. The red and green curves are \eqref{eq:appc-curve-h} and \eqref{eq:appc-curve-baryonic}, for $(h_1,h_2,h_3,h_4,h_5)=(6,-10,-11,12,-6)$. The red diamonds identify the tangencies of \eqref{eq:appc-curve-h} to the lines containing the sides; the green squares mark the intersections of \eqref{eq:appc-curve-baryonic} with these lines.}
 \label{fig:appc-dp2}
\end{figure}

For $dP_2$, the three curves are illustrated in Figure~\ref{fig:appc-dp2}. The blue conic is $N_Z(b)=0$, the red curve \eqref{eq:appc-curve-h} has degree four and the green curve \eqref{eq:appc-curve-baryonic} is a line. The internal point of the toric diagram does not enter any of these equations. We use the real sections in the figure to illustrate the geometry; the counting is in the complex projective Reeb plane.

\begin{figure}[htbp]
 \centering
 \includegraphics[width=0.95\textwidth]{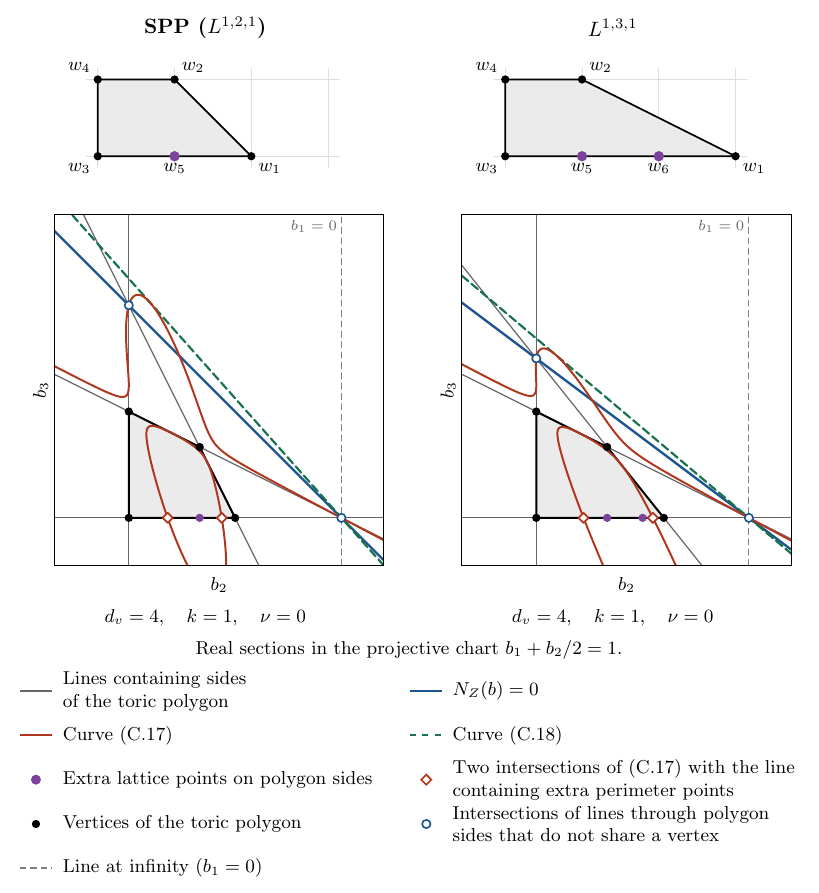}
 \caption{The SPP and $L^{1,3,1}$ have one and two additional lattice points on the side connecting $w_3$ and $w_1$, respectively. The curves are shown in the real section of the projective chart $b_1+b_2/2=1$. The vertex charges are $(h_1,h_2,h_3,h_4)=(5,-1,5,1)$, with $h_5=-1$ for the SPP and $(h_5,h_6)=(-1,2)$ for $L^{1,3,1}$. The red diamonds mark the two distinct intersections replacing the tangency of \eqref{eq:appc-curve-h} with the line containing that side. The two diagrams have the same $d_v$, $k$ and $\nu$.}
 \label{fig:appc-spp}
\end{figure}

For the polygon defined by its vertices, the restriction of the numerator obtained from \eqref{eq:appc-master} to the line $\det(b,v_I,v_{I+1})=0$ is
\begin{equation}\label{eq:appc-first-curve-side}
\begin{aligned}
&\frac{\mathcal V(b;\{h_I\})}{(2\pi)^3}\prod_J\det(b,v_J,v_{J+1})\\
&\quad=\frac{N_Z(b)}{2}\left(
\frac{h_I\det(b,v_{I+1},v_{I+2})+
h_{I+1}\det(v_I,b,v_{I+2})}{\det(v_I,v_{I+1},v_{I+2})}
\right)^2 .
\end{aligned}
\end{equation}
The left-hand side is evaluated after clearing denominators. Writing $b=\alpha v_I+\beta v_{I+1}$ on this line, the expression in parentheses is $\alpha h_I+\beta h_{I+1}$. On a side containing additional points, \eqref{eq:appc-correction-inverse} changes the restriction to
\begin{equation}\label{eq:appc-first-curve-extra}
 \frac{N_Z(b)}{2}\left((\alpha h_I+\beta h_{I+1})^2-\alpha\beta Q_{I,I+1}^{\,2}\right).
\end{equation}
This follows from \eqref{eq:appc-side}, as the product of the other determinants on the line is $\alpha\beta N_Z(b)$. Thus, besides the intersections with $N_Z(b)=0$, there is one double contact on a side without additional points and two distinct intersections on a side with additional points, for generic charges. For $dP_2$ the former are the five red diamonds in Figure~\ref{fig:appc-dp2}(c). Figure~\ref{fig:appc-spp} illustrates how the contact splits for the SPP and $L^{1,3,1}$. The discriminant of the quadratic expression in \eqref{eq:appc-first-curve-extra} is generically nonzero, independently of the number of points on the side.

We also need the Euler characteristics of the two curves. Away from the lines containing the sides, the full quadratic form is invertible. The derivatives of its inverse quadratic form with respect to the charges cannot all vanish unless the charge vector annihilates the space $\sum_Iv_I\Delta_I\propto b$. The latter would require all the baryonic charges to vanish. Hence \eqref{eq:appc-curve-h} is smooth there for generic charges. The intersections in \eqref{eq:appc-first-curve-extra} are simple. At a double contact in \eqref{eq:appc-first-curve-side} the coefficient of the term transverse to the line is nonzero for generic charges: completing the square along the baryonic directions gives this coefficient proportional to the inverse baryonic quadratic form evaluated on the baryonic charges, which are independent of $\alpha h_I+\beta h_{I+1}$. At an intersection of the lines containing two sides that do not share a vertex, the master volume has two separate simple poles, with nonzero residues for generic charges. Its numerator therefore has a nonzero linear term. At a vertex the numerator is nonzero because both vanishing determinants occur in the denominator of the term proportional to the square of the charge of that vertex. These observations establish that \eqref{eq:appc-curve-h} is smooth also on the lines.

The polynomial in \eqref{eq:appc-curve-baryonic} is proportional to the determinant of the baryonic quadratic form times its inverse evaluated on the baryonic charges. By \eqref{eq:appc-baryonic-det} and \eqref{eq:appc-compress}, the determinant of the baryonic quadratic form is proportional to $N_Z(b)$ multiplied by one factor $\det(b,v_J,v_K)$ for each side containing additional points. Restricting the polynomial in \eqref{eq:appc-curve-baryonic} to such a line gives, up to a nonzero constant,
\begin{equation}\label{eq:appc-second-curve-side}
 N_Z(b)\prod_{\substack{\text{other sides }(M,N)\\\text{with additional points}}}
 \det(b,v_M,v_N),
\end{equation}
using the simple pole in \eqref{eq:appc-correction-inverse}. The curve intersects this line only at its intersections with lines containing sides that do not share a vertex or with another line containing a side with additional points.

Where the baryonic quadratic form is invertible, \eqref{eq:appc-curve-baryonic} is smooth for generic charges by the same argument as for \eqref{eq:appc-curve-h}. At a point of $N_Z(b)=0$ away from the lines, the baryonic form has exactly one null direction, being the restriction of a nondegenerate quadratic form to a hyperplane. The curve \eqref{eq:appc-curve-baryonic} passes through this point only if the corresponding baryonic charge vanishes. For generic charges these contacts are at smooth points of $N_Z(b)=0$. Completing the square in the nondegenerate directions separates the simple pole of the inverse baryonic form on $N_Z(b)=0$ from its regular part. The residue is proportional to the square of the charge along the null direction. At a contact, the regular part is the inverse form evaluated on the other baryonic charges, and is generically nonzero. Its vanishing would impose a second independent condition on the charges at a varying point of a curve. The squared charge in the numerator of the simple pole has vanishing first derivatives at a contact. The regular part therefore gives a nonzero transverse derivative of the numerator of the inverse form, so \eqref{eq:appc-curve-baryonic} is smooth there.\footnote{The same argument applies at a smooth point of a line containing a side with additional points, although on the open part of this line the corresponding extra charge is generically nonzero. If the dimension of the baryonic space is one, the numerator of its inverse evaluated on the charge is a nonzero constant and there are no contacts.}

There is one further case in \eqref{eq:appc-second-curve-side}. At the intersection of the lines containing two sides $(I,I+1)$ and $(J,J+1)$ with additional points and no shared vertex, the determinant of the baryonic form is locally given, up to a nonvanishing factor, by
\begin{equation}\label{eq:appc-r-triple}
 \det(b,v_I,v_{I+1})\det(b,v_J,v_{J+1})N_Z(b).
\end{equation}
The three factors have distinct linear terms by \eqref{eq:appc-side}. The form has three independent null directions, one associated with the vertices and one with each of the two sides. After clearing the denominators of the inverse form, the leading term of \eqref{eq:appc-curve-baryonic} is a quadratic polynomial obtained by taking the three pairwise products of the linear terms of the factors in \eqref{eq:appc-r-triple}, each weighted by the square of the charge associated with the corresponding pole, up to nonzero constants. These three products are linearly independent, as one can see by restricting to the zero of each linear term in turn. For generic charges this leading quadratic polynomial has two distinct linear factors, and neither vanishes along any of the three lines defined by the linear terms in \eqref{eq:appc-r-triple}. At crossings with only two vanishing factors the analogous numerator has a nonzero linear term, as the inverse form is a sum of two simple poles with nonzero residues. Thus the only singularities of \eqref{eq:appc-curve-baryonic} are the ordinary double points at the $k(k-1)/2-\nu$ pairs of sides with additional points that do not share a vertex.

The genus formula for smooth plane curves gives $(d_v-2)(d_v-3)/2$ for the genus of \eqref{eq:appc-curve-h}. The Euler characteristic is the degree of the curve multiplied by the difference between three and the degree. For a singular reduced plane curve one must add the sum of its Milnor numbers \cite{Milnor1968}. The preceding analysis gives for \eqref{eq:appc-curve-h} and \eqref{eq:appc-curve-baryonic}, respectively,
\begin{equation}\label{eq:appc-charge-euler}
 (d_v-1)(4-d_v),\qquad
 (d_v+k-4)(7-d_v-k)+\frac{k(k-1)}2-\nu.
\end{equation}
For $d_v+k=4$ the second expression is zero, as appropriate for the absent curve.

\subsection{The computation of \texorpdfstring{$n$}{n}}\label{appc:count-n}
We first consider the solutions of \eqref{dpq} for which the right-hand side of \eqref{dpa} grows as $\Lambda^a$, with $a>2$. Differentiating this expression with respect to $\Lambda$ at fixed $Q_I$ and $\omega_1\omega_2$, we obtain from \eqref{eq:degree-diff}
\begin{equation}\label{eq:appc-general-exponent}
 \frac{\sum_Ih_I\Delta_I}{\sum_I\Delta_I}\sim\frac{3\Lambda}{a}.
\end{equation}
Restricting \eqref{dpq} to chemical potentials satisfying $\sum_Iv_I\Delta_I\propto b$, we obtain the extremization equations for the quadratic form in \eqref{eq:appc-area}, with the right-hand side proportional to
\begin{equation}\label{eq:appc-shifted}
 h_I-\frac{\sum_Jh_J\Delta_J}{3\sum_J\Delta_J}.
\end{equation}
The second term comes from differentiating the overall factor $\sum_I\Delta_I/b_1$ in \eqref{eq:appc-area}. Equation \eqref{eq:appc-general-exponent} then gives the common leading behavior $(1-1/a)\Lambda$.

For $\det(b,v_I,v_{I+1})\neq0$ for all $I$, the quadratic form is invertible by \eqref{eq:appc-full-det} and the reduction of the additional baryonic directions. Varying \eqref{eq:appc-area} at fixed $b_1$ and $\omega_1\omega_2$ and using \eqref{dpq}, we obtain
\begin{equation}
\begin{aligned}
 &\sum_I\left(h_I-\frac{\sum_Jh_J\Delta_J}{3\sum_J\Delta_J}\right)\delta\Delta_I\\
 &=-\frac{N^2\sum_I\Delta_I}{2b_1\omega_1\omega_2}
 \delta\left(\sum_{J<K}\det(b,v_J,v_K)\Delta_J\Delta_K\right).
\end{aligned}
\end{equation}
Here the sum includes the additional perimeter points, or equivalently their reduction in \eqref{eq:appc-compress}. The coefficients in \eqref{eq:appc-shifted} and the overall factor multiplying the quadratic form can be kept fixed in this variation. Solving the linear equations on $\sum_Iv_I\Delta_I\propto b$ using \eqref{eq:appc-master} gives a stationary value proportional to the master volume. The remaining variations with respect to $b_2$ and $b_3$ thus give
\begin{equation}\label{eq:appc-master-critical}
 \frac{\partial}{\partial b_i}\mathcal V\left(b;\left\{h_I-\frac{\sum_Jh_J\Delta_J}{3\sum_J\Delta_J}\right\}\right)=0,
 \qquad i=2,3,
\end{equation}
where the derivatives are taken at fixed $b_1$ and fixed Kähler parameters. For diagrams with additional perimeter points, the evaluation of the master volume includes \eqref{eq:appc-correction-inverse} for each of the corresponding sides.

Evaluating the inverse of the quadratic form at these parameters and contracting \eqref{dpq} with the $\Delta_I$, we obtain
\begin{equation}\label{eq:appc-master-contraction}
\frac{\mathcal V\left(b;\left\{h_I-\frac{\sum_Jh_J\Delta_J}{3\sum_J\Delta_J}\right\}\right)}{(2\pi)^3}
=-\frac{N^2}{3b_1\omega_1\omega_2}
\left(\sum_I\Delta_I\right)\left(\sum_Ih_I\Delta_I\right).
\end{equation}
The analogous master-volume identity in \cite{Hosseini:2019use} uses different equations for the Kähler parameters. Dividing the parameters in \eqref{eq:appc-shifted} by their common part, we obtain
\begin{equation}\label{eq:appc-perturbation}
 1+\frac{Q_I}{\displaystyle\Lambda-\frac{\sum_Jh_J\Delta_J}{3\sum_J\Delta_J}}.
\end{equation}
We will use the inverse of the denominator in \eqref{eq:appc-perturbation} as the small parameter in the large-$\Lambda$ limit; it is of order $\Lambda^{-1}$ by \eqref{eq:appc-general-exponent}. Equations \eqref{dpa}, \eqref{eq:appc-general-exponent} and \eqref{eq:appc-master-contraction} show that the master volume evaluated at \eqref{eq:appc-perturbation}, at fixed nonzero $b_1$, grows as $\Lambda^{a-3}$. Its additional terms from \eqref{eq:appc-correction-inverse} are quadratic in the small parameter.

We next show that $b$ cannot approach a pole of the master volume in this limit. At fixed nonzero $b_1$, the common limiting value of the parameters in \eqref{eq:appc-perturbation} is one. Equation \eqref{eq:appc-first-curve-side} then gives a nonvanishing residue at a point lying on just one of the lines containing the sides, excluding a solution of \eqref{eq:appc-master-critical} tending to such a point. At a finite intersection of the lines containing two sides that do not share a vertex, the two vanishing determinants never appear in the same denominator of \eqref{eq:appc-master}. Differentiating with respect to the determinant that is smaller in absolute value while fixing the other gives a double pole with a nonvanishing leading coefficient. At a vertex $v_I$ the term proportional to $h_I^2$ in \eqref{eq:appc-master} has both determinants in its denominator, with a nonvanishing numerator. Its derivative with respect to either determinant dominates the derivatives of the other terms. The pole corrections from \eqref{eq:appc-correction-inverse} do not change any of these leading coefficients. All these finite limits on the lines containing the sides are therefore excluded.

At a finite limit of $b$ away from the poles, the master volume at \eqref{eq:appc-perturbation} is analytic in the small parameter. Along solutions of \eqref{eq:appc-master-critical}, its total derivative with respect to this parameter coincides with its partial derivative at fixed $b$, which remains finite. If the master volume approaches zero, it must therefore vanish at least as fast as $\Lambda^{-1}$. This argument also applies to expansions in fractional powers of $\Lambda^{-1}$.

We now consider the limits on $b_1=0$ in the projective Reeb plane. In a chart containing a limiting point, for instance $b_2=1$, the redundancy of the Kähler parameters \cite{Hosseini:2019use} permits us to replace the common term $1$ in \eqref{eq:appc-perturbation} by $b_1(v_I)_2$. All numerators in \eqref{eq:appc-master} are then quadratic in quantities of order $b_1$ or $\Lambda^{-1}$. At most two denominators vanish, corresponding to parallel sides when both vanish. They never occur in the same term of \eqref{eq:appc-master}. To return to the chart of fixed nonzero $b_1$ we multiply the value of the master volume by $b_1$, using its homogeneity of degree $-1$. If none of the determinants vanishes faster than $b_1$, the resulting value and its derivative with respect to the small parameter approach zero. Stationarity again requires a value of order $\Lambda^{-1}$ or smaller.

If $\det(b,v_I,v_{I+1})$ vanishes faster than $b_1$, any other vanishing determinant is of order $b_1$, because the corresponding sides are parallel. The residue of the first pole must be
$O\big(\left|\det(b,v_I,v_{I+1})/b_1\right|^2(|b_1|+|\Lambda|^{-1})^2\big)$
by \eqref{eq:appc-master-critical}.\footnote{The residues in the local chart are quadratic in the parameters, of order $(|b_1|+|\Lambda|^{-1})^2$. At fixed $b_1$, the derivatives of the other terms with respect to $\det(b,v_I,v_{I+1})$ are at most $O((|b_1|+|\Lambda|^{-1})^2/|b_1|^2)$. The derivative of the pole itself divides its residue by $\det(b,v_I,v_{I+1})^2$. On this line write $b=\alpha v_I+\beta v_{I+1}$, with $\alpha+\beta=b_1$. Both $\alpha$ and $\beta$ are nonzero at the point on $b_1=0$. Equation \eqref{eq:appc-first-curve-side} gives the residue $(\alpha h_I+\beta h_{I+1})^2/(2\alpha\beta)$, with the additional term from \eqref{eq:appc-correction-inverse} when present.}
Equation \eqref{eq:appc-first-curve-side} then requires $b_1=O(\Lambda^{-1})$, because otherwise the residue divided by $b_1^2$ would approach a nonzero constant. The contributions to the master volume in the chart of fixed nonzero $b_1$ are consequently $O(\Lambda^{-2})$.

All limits just considered are incompatible with the required behavior $\Lambda^{a-3}$ for $a>2$. At a finite point where the volume is finite and nonvanishing this behavior instead requires $a=3$. Taking the large-$\Lambda$ limit of \eqref{eq:appc-master-critical}, the common values of the Kähler parameters reduce the master volume to the Sasakian volume. We recover
\begin{equation}\label{eq:appc-volume-critical}
 \frac{\partial\operatorname{Vol}(Y_5)(b)}{\partial b_i}=0,
 \qquad i=2,3.
\end{equation}
Conversely, at such a point the baryonic quadratic form is nondegenerate, by \eqref{eq:appc-baryonic-det} and the additional factors associated with the sides with perimeter points.

At fixed $b$ and $\sum_I\Delta_I$, the only allowed variations of the chemical potentials are along the baryonic directions. At vanishing baryonic charges, the chemical potentials associated with additional perimeter points vanish by \eqref{eq:appc-collinear-eq}. We can thus solve the baryonic equations at vanishing baryonic charges using the solution given after \eqref{eq:appc-master}, with all Kähler parameters equal to $-1/(2b_1)$ as in the derivation of \eqref{eq:appc-baryonic-det}. For this choice of normalization, contracting the linear equations with the chemical potentials and using the homogeneity of \eqref{eq:appc-master}, we obtain
\[
 2\sum_{J<K}\det(b,v_J,v_K)\Delta_J\Delta_K
 =-\frac{\sum_I\Delta_I}{2b_1}
 =\frac{\operatorname{Vol}(Y_5)(b)}{(2\pi)^3}.
\]
Restoring the overall normalization of the chemical potentials and substituting into \eqref{eq:appc-area}, we recover the relation between the trial central charge and the Sasakian volume \cite{Butti:2005vn},
\begin{equation}\label{eq:appc-volume-ext}
 \sum_{I,J,K}C_{IJK}\Delta_I\Delta_J\Delta_K
 =\frac{6\pi^3(\sum_I\Delta_I)^3}{b_1^3\operatorname{Vol}(Y_5)(b)}.
\end{equation}
The remaining equation fixes the square of the overall scale with a nonzero coefficient at each critical point with finite nonzero volume. The two choices of sign give the same value of the right-hand side of \eqref{dpa}. The remaining two equations are analytic perturbations of \eqref{eq:appc-volume-critical} in $\Lambda^{-1}$, and the number of branches equals the local intersection multiplicity of the critical equations.\footnote{Two analytic equations in two variables with an isolated common zero conserve their local intersection multiplicity under a small analytic deformation. The local algebra of the two equations with the deformation parameter adjoined is finite over the parameter disk and is a one-dimensional complete intersection. The parameter is regular, so the algebra is a free module over the local ring of the disk, of rank equal to the multiplicity at zero. This argument also applies to a multiple critical point.} It thus suffices to count the isolated critical points of the complex volume in the chart $b_1=1$, excluding its zeros and poles.

The function $b_1^3\operatorname{Vol}(Y_5)(b)$ is homogeneous of degree zero. Its critical equations at fixed nonzero $b_1$ coincide with \eqref{eq:appc-volume-critical}. The result of \cite{CHKS} relates their number to the Euler characteristic of the region where this function is finite and nonvanishing. We check the required properties of its zeros and poles using \eqref{eq:volNZ} and \eqref{eq:appc-side}.

The zeros along $N_Z(b)=0$ have order one, and those along $b_1=0$ have order three (four if the latter is a component of $N_Z(b)=0$). The poles along the lines containing the sides are simple. At an intersection of two lines containing sides that do not share a vertex, the curve $N_Z(b)=0$ is smooth and transverse to both lines. Resolving their common intersection introduces a curve along which the order of $b_1^3\operatorname{Vol}(Y_5)(b)$ is
\begin{equation}\label{eq:appc-resolve-finite}
 \underbrace{-1-1}_{\text{two poles}}+\underbrace{1}_{N_Z(b)=0}=-1,
\end{equation}
while the order at the curve introduced by resolving the intersection of two parallel lines on $b_1=0$ is
\begin{equation}\label{eq:appc-resolve-infinity}
 \underbrace{-1-1}_{\text{two poles}}+\underbrace{1}_{N_Z(b)=0}+\underbrace{3}_{b_1=0}=2.
\end{equation}
The second expression also holds when $b_1=0$ is a component of $N_Z(b)=0$. Figure~\ref{fig:appc-dp2}(b) illustrates both types of intersection. The lines associated with the poles meet the new curve at distinct points and do not meet the transforms of $N_Z(b)=0$ or $b_1=0$ there. At a vertex of the toric diagram the two poles already intersect transversely. All further resolutions involve only zeros, so the orders along the new curves are positive. Therefore none of the curves introduced by the resolution has order zero.

Denoting by $U$ the projective Reeb plane with the $d_v$ lines containing the sides removed, we obtain
\begin{equation}\label{eq:appc-n-topology}
 n=\chi\big(U\setminus\{N_Z(b)=0\}\big)
 -\chi\big((U\cap\{b_1=0\})\setminus\{N_Z(b)=0\}\big).
\end{equation}
Here $\chi$ denotes the Euler characteristic.\footnote{On the resolved plane, the differential of $b_1^3\operatorname{Vol}(Y_5)(b)$ divided by this function has nonzero logarithmic coefficients at the zeros and poles, equal to their orders. Its zeros are therefore away from the boundary. The critical locus is closed in the resolved projective surface and contained in an affine open subset of the original Reeb plane, so it is finite. The result of \cite{CHKS} counts these zeros with multiplicity by the top Chern number of the logarithmic cotangent bundle, which equals the Euler characteristic of the region in \eqref{eq:appc-n-topology}.} This is the same region of the Reeb plane that will enter the computation of $r$.

No three lines containing the sides meet at the same point. Removing each of the $d_v$ lines from the projective plane and accounting for their pairwise intersections gives $\chi(U)=3-2d_v+d_v(d_v-1)/2$. The curve $N_Z(b)=0$ has degree $d_v-3$ and intersects these lines at the $d_v(d_v-3)/2$ distinct points in \eqref{eq:appc-side}. Its Euler characteristic is $(d_v-3)(6-d_v)+\mu$, so the first term in \eqref{eq:appc-n-topology} is
\begin{equation}\label{eq:appc-volume-open}
 \begin{aligned}
 \chi\big(U\setminus\{N_Z(b)=0\}\big)={}&3-2d_v+\frac{d_v(d_v-1)}2\\
 &-\left((d_v-3)(6-d_v)+\mu-\frac{d_v(d_v-3)}2\right)\\
 ={}&2d_v^2-13d_v+21-\mu.
 \end{aligned}
\end{equation}

If $b_1=0$ is not a component of $N_Z(b)=0$, it meets the $d_v$ lines at $d_v-p_\parallel$ distinct points. Of these, $p_\parallel$ also belong to $N_Z(b)=0$. Hence
\begin{equation}\label{eq:appc-infinity-euler}
 \chi\big((U\cap\{b_1=0\})\setminus\{N_Z(b)=0\}\big)
 =2-d_v+2p_\parallel-c_\infty.
\end{equation}
If $b_1=0$ is a component of $N_Z(b)=0$, every side must have a parallel side, by \eqref{eq:appc-side}. In this case $2p_\parallel=d_v$ and $c_\infty=2$, so both sides of \eqref{eq:appc-infinity-euler} vanish. Combining \eqref{eq:appc-n-topology}--\eqref{eq:appc-infinity-euler} gives
\begin{equation}\label{eq:appc-n}
 n=2d_v^2-12d_v+19-\mu-2p_\parallel+c_\infty,
\end{equation}
in agreement with \eqref{eq:n-general}. This count is independent of $k$. The generic value $n=2d_v^2-11d_v+16$ agrees with the count of complex critical points of the polar area obtained in \cite{Qu:2026tlv}.

For $dP_2$, five lines and the smooth conic shown in Figure~\ref{fig:appc-dp2}(b) give $\chi(U\setminus\{N_Z(b)=0\})=6$. The conic is tangent to $b_1=0$ at the intersection of the parallel lines, so there are four points removed from $b_1=0$ and its remaining Euler characteristic is $-2$. Equation \eqref{eq:appc-n-topology} gives $n=6-(-2)=8$. For $dP_3$, the numerator factors into $b_1$ and a smooth conic with two transverse intersections, giving $\mu=2$. The first term in \eqref{eq:appc-n-topology} is thirteen and the second term vanishes, so $n=13$.

\subsection{The relation between \texorpdfstring{$r$}{r} and \texorpdfstring{$n$}{n}}\label{appc:count-r}
Equation \eqref{eq:degree-diff} implies that, for generic $h_I$ and fixed $\omega_1\omega_2$, two solutions of \eqref{dpq} giving the same value of the right-hand side of \eqref{dpa} can differ only by an overall sign of the $\Delta_I$. The integer $r$ therefore equals the degree of the projective map defined by the polynomials $\sum_{J,K}C_{IJK}\Delta_J\Delta_K$. The nondegeneracy discussed in section 5.1 ensures that the generic fibre is finite and its solutions are simple. We may compute this degree after the reduction in \eqref{eq:appc-compress}. The vertex charges and the charge combinations associated with the additional perimeter points can be varied independently, and generic choices give generic charges of the reduced problem.

The result of \cite{DimcaPapadima} expresses $r$ as $(-1)^{d_v+k-1}$ times the Euler characteristic of $\mathbb{CP}^{d_v+k-1}$ after removing the zero locus of the numerator of \eqref{se} and the hyperplane $\sum_I h_I\Delta_I=0$. The numerator vanishes if $\sum_Iv_I\Delta_I=0$. We can therefore project the remaining space onto the projective Reeb plane by $\sum_Iv_I\Delta_I\propto b$. At a fixed projective point $b$, we choose a representative of the chemical potentials satisfying $\sum_Iv_I\Delta_I=b$. This is a choice of projective scale for the count, not a change of the constraint \eqref{constraint}. The fibre is an affine space of dimension $d_v+k-3$, with coordinates along the baryonic directions. We must remove the zeros of the quadratic expression in \eqref{eq:appc-area} and the hyperplane $\sum_I h_I\Delta_I=0$ from this affine space.

For $dP_2$, there are two baryonic directions. The fibre at a generic point of the Reeb plane is thus $\mathbb C^2$ with an affine conic and a line removed. The conic is nondegenerate, with Euler characteristic zero. The line meets it at two points, so the part of the affine plane that belongs to the line but not the conic has Euler characteristic $1-2=-1$. The Euler characteristic of the remaining fibre is $1-0-(-1)=2$. More generally, a nonzero level set of a nondegenerate quadratic form has Euler characteristic zero in an even number of complex variables and two in an odd number. At zero level it is one.\footnote{One can replace two squares by the product of two variables. Where the first variable is nonzero, solving for the second leaves a factor $\mathbb C\setminus\{0\}$, with zero Euler characteristic. Setting the first variable to zero reduces the computation to a quadratic form in two fewer variables. Starting from zero and one variable gives the two statements. Directions along which the form is constant do not affect the Euler characteristic. If the expression is linear in a variable with nonzero coefficient, solving for it gives an affine space, so removing its zeros gives zero Euler characteristic.} At a generic point both the quadratic equation and its restriction to $\sum_Ih_I\Delta_I=0$ have nonzero stationary values. The difference of their affine counts, including the factor $(-1)^{d_v+k-1}$, gives two as in the example.

We now explain how this count changes on the three curves in Figure~\ref{fig:appc-dp2}. Away from $N_Z(b)=0$ in $U$, the baryonic form is invertible by \eqref{eq:appc-baryonic-det}. Its stationary value on $\sum_Iv_I\Delta_I=b$ is nonzero, as follows from \eqref{eq:appc-full-det} or \eqref{eq:appc-volume-ext}.

The curve \eqref{eq:appc-curve-baryonic} is precisely where the quadratic part of the restriction to $\sum_I h_I\Delta_I=0$ has a null direction. The curve \eqref{eq:appc-curve-h} instead determines the degeneracy of \eqref{eq:appc-area} on $\sum_Iv_I\Delta_I\propto b$ with $\sum_I h_I\Delta_I=0$, by the cofactor formula applied to \eqref{eq:appc-master}. This is the homogeneous quadratic form obtained from the restricted affine expression by allowing $\sum_Iv_I\Delta_I$ to be an arbitrary multiple of $b$.

Away from \eqref{eq:appc-curve-baryonic} the restricted affine expression has a nondegenerate quadratic part. Its stationary value vanishes precisely on \eqref{eq:appc-curve-h}: completing the square leaves this value multiplying the square of the proportionality coefficient in $\sum_Iv_I\Delta_I\propto b$. At these points the Euler characteristic of the region removed by the charge hyperplane is zero, reducing the contribution to $r$ by one.

On \eqref{eq:appc-curve-baryonic}, the quadratic part has precisely one null direction because it is a hyperplane restriction of a nondegenerate baryonic form. The homogeneous quadratic form on the charge hyperplane is nondegenerate away from \eqref{eq:appc-curve-h}, so the affine expression must contain a nonzero linear term along the null direction. The Euler characteristic of the region removed by the charge hyperplane is again zero.

At an intersection of \eqref{eq:appc-curve-h} and \eqref{eq:appc-curve-baryonic} away from $N_Z(b)=0$, this linear term vanishes. The homogeneous form on the charge hyperplane has at most one null direction, being a hyperplane restriction of the nondegenerate full form. After completing the square in the remaining baryonic directions, its stationary value must therefore be nonzero: otherwise the homogeneous form would have a second null direction. The remaining nondegenerate quadratic part has two fewer directions than the original baryonic form. Their contributions to the Euler characteristic of the two affine regions are equal, and the difference is zero. This argument also applies if the two curves are tangent.

At $N_Z(b)=0$ in $U$, the baryonic form has one null direction. The full quadratic form is invertible, so on the affine fibre the expression depends linearly on this null direction, with nonzero coefficient. Removing its zeros has zero Euler characteristic. If the associated baryonic charge is nonzero, the hyperplane fixes the null component, leaving a nondegenerate quadratic form. Its stationary value vanishes precisely on \eqref{eq:appc-curve-h}, as can be seen by restricting the full form to the charge hyperplane and taking its determinant. Thus the contribution to $r$ is one on $N_Z(b)=0$ away from the charge-dependent curves and zero at its intersection with \eqref{eq:appc-curve-h}. If the associated charge is zero, the null component remains linear also after restricting to the hyperplane, so the contribution is zero. This last case corresponds to \eqref{eq:appc-curve-baryonic}. For generic charges no point of $U$ belongs to all three curves. Indeed, the charge annihilating the null direction is one linear condition, and \eqref{eq:appc-curve-h} imposes a further independent quadratic condition on the charges of the other baryonic directions.\footnote{At a point of $N_Z(b)=0$ the full form couples the null baryonic direction to the proportionality coefficient in $\sum_I v_I\Delta_I\propto b$. In a basis with these two coordinates first, their two-dimensional form is invertible and the inverse vanishes on the charge of the proportionality coefficient alone. With the null baryonic charge set to zero, the full inverse evaluated on the charges is therefore the inverse on the remaining baryonic directions. If there are any such directions it is a nonzero quadratic form; its additional vanishing imposes a second condition. If there are none, the restriction of the baryonic form to the charge hyperplane is zero-dimensional and \eqref{eq:appc-curve-baryonic} is absent.} A curve of possible $b$ cannot generically supply two independent conditions on the charges. Including the factor $(-1)^{d_v+k-1}$, the contribution at a point of $U$ is therefore two away from the three curves, one on a single curve and zero at an intersection of two curves.

By additivity of the Euler characteristic we can sum the contributions over $U$, multiplying the Euler characteristic of each region by the common contribution of its fibres. The result is
\begin{equation}\label{eq:appc-affine-charge-curves}
\begin{aligned}
\text{Contribution to }r\text{ from }U
={}&\chi(U)+\chi(U\setminus\{N_Z(b)=0\})\\
 &-\chi(\text{curve \eqref{eq:appc-curve-h} in }U)
  -\chi(\text{curve \eqref{eq:appc-curve-baryonic} in }U).
\end{aligned}
\end{equation}
The last two characteristics refer to the portions of the two charge-dependent curves in $U$. The second term is already present in \eqref{eq:appc-n-topology}. In the difference $r-n$ we therefore never need to compute the Euler characteristic of $N_Z(b)=0$ separately.

We next account for the points on the lines containing the sides. The affine description makes the role of the additional perimeter points particularly simple. On a line containing a side with additional points, the quadratic expression in \eqref{eq:appc-compress} is independent of the corresponding extra baryonic chemical potential. The charge hyperplane removes a single value of this chemical potential for each choice of the other coordinates, because its conjugate charge is generically nonzero. The remaining fibre has a factor $\mathbb C\setminus\{0\}$ and hence zero Euler characteristic. This holds everywhere on such a line, including its intersections with other lines.

On the line $\det(b,v_I,v_{I+1})=0$ there is a vector in the kernel of the full form supported on the two endpoints: writing $b=\alpha v_I+\beta v_{I+1}$, its nonzero components are $\Delta_I=\alpha$ and $\Delta_{I+1}=\beta$. This follows directly from \eqref{eq:appc-area}, choosing the cyclic order starting at $I$ and using $\det(b,\alpha v_I+\beta v_{I+1},v_J)=0$. At an intersection of the lines containing two sides that do not share a vertex the two such vectors have disjoint support and both map to $b$. They are independent, and their difference is a null baryonic direction. The order two of the determinant in \eqref{eq:appc-full-det} also shows that there are no other null directions of the full form for the vertices alone. If both sides have no additional points, the generic charge along the null baryonic direction is nonzero, so the same argument with $\mathbb C\setminus\{0\}$ gives zero Euler characteristic. If either side contains additional points the count is already zero.

On the open part of a line containing a side without additional points, the baryonic form is invertible by \eqref{eq:appc-side}. Its stationary value on the affine fibre is zero because the full form has the null vector just described. The Euler characteristic of the affine fibre with only the zeros of this form removed is zero. Restricting to the charge hyperplane gives a nondegenerate form at nonzero level unless \eqref{eq:appc-curve-h} or \eqref{eq:appc-curve-baryonic} passes through the point. Equation \eqref{eq:appc-first-curve-side} shows that the red curve meets the open part of the line precisely where the charge hyperplane contains the endpoint solution described above. At that point the stationary value on the charge hyperplane is zero. Away from this contact, the charge hyperplane does not contain the stationary point. If the quadratic part of the restriction is nondegenerate, the normal to the charge hyperplane in the baryonic form has nonzero norm. The stationary value is then the quadratic form evaluated on a nonzero displacement along this normal and is nonzero. If the restriction is degenerate, the normal is a null direction tangent to the hyperplane. Its pairing with a displacement from the stationary point to the charge hyperplane is nonzero, giving a linear term along this direction. The second case occurs on \eqref{eq:appc-curve-baryonic}. The two conditions cannot hold simultaneously on the open part of the line for generic charges, as they involve independent charge combinations. Thus the contribution is one away from the two curves and zero at their intersections with the line. At a vertex shared by two sides without additional points the baryonic form is again nondegenerate, and the stationary value of the full form on the affine fibre is zero. Neither charge-dependent curve passes through this fixed point for generic charges, so the same contribution of one applies. Vertices incident on sides with additional points have zero contribution as explained above. This accounts for all points on the lines.

We can perform the count directly in $r-n$. Subtracting \eqref{eq:appc-n-topology} from the preceding fibre count leaves $\chi(U)$ and the term in \eqref{eq:appc-infinity-euler}, as well as the contributions associated with the two charge-dependent curves. We combine the latter contributions with their intersections on the lines, rather than computing each characteristic with all the intersection points removed.

The curve \eqref{eq:appc-curve-h} passes through the $d_v(d_v-3)/2$ intersections of the lines containing sides that do not share a vertex. Besides these, it meets the lines at $d_v-k$ double contacts and $2k$ simple intersections, by \eqref{eq:appc-first-curve-side} and \eqref{eq:appc-first-curve-extra}. The double contacts occur on lines whose contribution to $r$ decreases by one at these points. Their count therefore cancels the subtraction from the Euler characteristic of \eqref{eq:appc-curve-h} on $U$. The intersections along the lines containing sides with additional points do not require any such subtraction, as these lines already give zero. The total term associated with \eqref{eq:appc-curve-h} in $r-n$ is thus
\begin{equation}\label{eq:appc-affine-red-count}
 -(d_v-1)(4-d_v)+\frac{d_v(d_v-3)}2+2k.
\end{equation}

For the curve \eqref{eq:appc-curve-baryonic}, the analogous cancellation occurs at all its intersections with the open parts of lines containing sides without additional points. At vertices and at intersections of two lines containing sides that do not share a vertex, neither of which has additional points, the polynomial in \eqref{eq:appc-curve-baryonic} is generically nonzero. In the former case the baryonic form is invertible, in the latter it has just one null direction and the charge along it is nonzero. Hence we only need the points where \eqref{eq:appc-curve-baryonic} meets a line containing a side with additional points. From \eqref{eq:appc-second-curve-side}, these are the $k(k-1)/2$ intersections of two such lines and the $k(d_v-k)-2k+2\nu$ intersections with the lines of sides without additional points that do not share a vertex. The second count follows by removing the $2k-2\nu$ shared vertices of the two types of sides from all $k(d_v-k)$ pairs. The Euler characteristic in \eqref{eq:appc-charge-euler} includes the $k(k-1)/2-\nu$ ordinary double points of the curve. The total term associated with \eqref{eq:appc-curve-baryonic} is
\begin{equation}\label{eq:appc-affine-green-count}
 -(d_v+k-4)(7-d_v-k)+k(d_v-k)-2k+3\nu.
\end{equation}
In this calculation only the points on the lines with additional directions were required; the number of intersections with the other lines does not enter separately.

There remain the $d_v-k$ lines containing sides without additional points, with the $d_v-1$ intersections removed from each, giving $(d_v-k)(3-d_v)$, and the $d_v-2k+\nu$ vertices shared by two sides without additional points. Their charge-dependent subtractions have already been included in \eqref{eq:appc-affine-red-count} and \eqref{eq:appc-affine-green-count}. Collecting all terms we obtain
\begin{equation}\label{eq:appc-affine-difference}
 \begin{aligned}
 r-n={}&\underbrace{3-2d_v+\frac{d_v(d_v-1)}2}_{U}
 +\underbrace{2-d_v+2p_\parallel-c_\infty}_{\text{\eqref{eq:appc-infinity-euler}}}\\
 &+\underbrace{-(d_v-1)(4-d_v)+\frac{d_v(d_v-3)}2+2k}_{\text{\eqref{eq:appc-curve-h}}}\\
 &+\underbrace{-(d_v+k-4)(7-d_v-k)+k(d_v-k)-2k+3\nu}_{\text{\eqref{eq:appc-curve-baryonic}}}\\
 &+\underbrace{(d_v-k)(3-d_v)}_{\text{lines}}
 +\underbrace{d_v-2k+\nu}_{\text{vertices}}\\
 ={}&2(d_v-4)(d_v-5)+4k(d_v-4)+4\nu\\
 &+d_v-3+2p_\parallel-c_\infty .
 \end{aligned}
\end{equation}
The sum of Milnor numbers of the singular points of $N_Z(b)=0$ has cancelled before evaluating its Euler characteristic. The correction $d_v-3+2p_\parallel-c_\infty$ has a simple geometric interpretation: a generic line in the Reeb plane meets the $d_v$ lines containing the sides and $N_Z(b)=0$ at $2d_v-3$ distinct points. The difference between the Euler characteristic in \eqref{eq:appc-infinity-euler} and that of the generic line with these points removed is $d_v-3+2p_\parallel-c_\infty$. The other terms in the last two lines of \eqref{eq:appc-affine-difference} do not depend on the choice of the line at infinity.

Adding \eqref{eq:appc-n} to \eqref{eq:appc-affine-difference} gives
\begin{equation}\label{eq:appc-r-general}
 r=4d_v^2-29d_v+56-\mu+4k(d_v-4)+4\nu,
\end{equation}
which reduces to \eqref{eq:r-general} for $k=0$. For $dP_2$, the six terms in the first five lines of \eqref{eq:appc-affine-difference} are $3,-2,9,-2,-10,5$, so $r-n=3$ and $r=8+3=11$. For $dP_3$, $r-n=11$ and $r=13+11=24$. In the SPP and $L^{1,3,1}$, $k=1$ and $\nu=0$, giving $r-n=2$ and $r=2+2=4$ despite the different numbers of additional points. Finally, for the full perimeter of the decagon in Figure~\ref{fig:decagon}, $r-n=179$ and $n=85$, giving $r=264$.

\subsection{Poles at finite \texorpdfstring{$\Lambda$}{Lambda}}\label{appc:finite-poles}
Suppose that the right-hand side of \eqref{dpa} has a pole at finite $\Lambda$. At fixed $\omega_1\omega_2$, \eqref{eq:degree-diff} gives
\begin{equation}
 \frac{\Delta_I}{\sum_J\Delta_J}
 =\frac{\partial_{Q_I}\sum_Jh_J\Delta_J}{\partial_\Lambda\sum_Jh_J\Delta_J}.
\end{equation}
The ratio approaches minus the derivative of the pole position with respect to $Q_I$, which is finite for generic charges, also when the local expansion involves fractional powers.

A pole in \eqref{dpa} requires $(\sum_I\Delta_I)^2/(\omega_1\omega_2)$ to diverge, as follows by differentiating with respect to $\Lambda$ in \eqref{eq:degree-diff}. Dividing \eqref{dpq} by this quantity, we find that
\begin{equation}\label{eq:appc-base}
 \sum_{J,K}C_{IJK}
 \frac{\Delta_J\Delta_K}{(\sum_L\Delta_L)^2}\longrightarrow0
 \qquad\text{for all }I.
\end{equation}
By homogeneity, the numerator of \eqref{se} divided by $(\sum_I\Delta_I)^3$ also vanishes. This use of ratios does not change the constraint on the chemical potentials in \eqref{constraint}. Equations \eqref{eq:appc-area} and \eqref{eq:appc-base} imply that the limiting ratios belong to the kernel of the full quadratic form, so at least one determinant in \eqref{eq:appc-full-det} vanishes.

On a line containing a side, away from the other lines, the null directions of the full form were determined in the computation of $r$: there is a vector supported on the two endpoints and, when there are additional perimeter points, one further baryonic direction. At an intersection of the lines containing two sides that do not share a vertex, the two sets of null directions are independent. In each case we complete the squares in the nondegenerate directions. In the latter case the mixed terms between the two sets contain the product of the two vanishing determinants and can also be eliminated locally by completing the squares.\footnote{Each of the endpoint null directions remains null along its corresponding line. Equation \eqref{eq:appc-full-det} ensures that the diagonal coefficients divided by their respective vanishing determinants are nonzero at the intersection. Completing the squares therefore requires no singular change of coordinates. The additional directions are already separated by \eqref{eq:appc-compress}. For this local calculation we write $\delta_I=\Delta_I/\sum_J\Delta_J$ and extend the expression to a neighborhood of $\sum_I\delta_I=1$ before restricting to this hyperplane. Dividing the cubic in the $\delta_I$ by $(\sum_I\delta_I)^3$ preserves the order of its derivatives, because the sum is nonzero and the cubic is already of order $\omega_1\omega_2/(\sum_J\Delta_J)^2$.}
The numerator of \eqref{se} divided by $(\sum_I\Delta_I)^3$ consequently has local nondegenerate quadratic terms and terms proportional to a vanishing determinant times a square of a null component, or to the product of the determinant and two independent null components for a side with additional points. Nonvanishing analytic factors can be absorbed in the local coordinates.

Equation \eqref{dpq} bounds the derivatives by $O(\omega_1\omega_2/(\sum_J\Delta_J)^2)$. For a term of the form $x u^2$ or $xuv$, its square is proportional to the product of its three derivatives (counting the repeated derivative in the first case):
\begin{equation} (xu^2)^2=(xu)^2u^2,\qquad (xuv)^2=(xu)(xv)(uv). \end{equation} This gives an upper bound of order $\omega_1^3\omega_2^3/(\sum_J\Delta_J)^6$ for the square of the normalized expression, including the nondegenerate quadratic terms. It follows by contraction of \eqref{dpq} that the right-hand side of \eqref{dpa} is finite in these limits. Thus neither a point on only one line nor an intersection of lines containing sides that do not share a vertex can give a pole.

The remaining case is a vertex of the toric diagram.

\begin{figure}[htbp]
 \centering
 \includegraphics[width=0.95\textwidth]{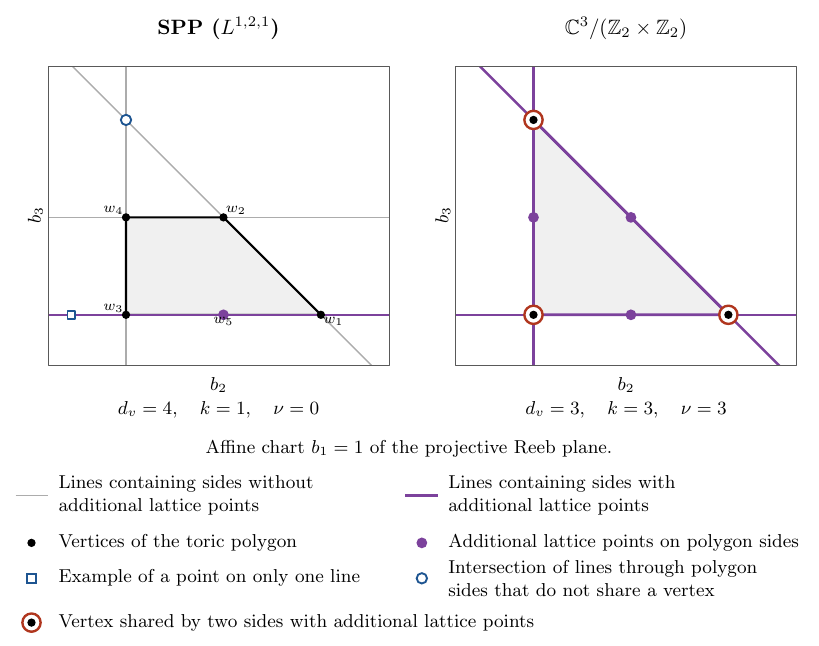}
 \caption{Geometry of the possible poles at finite $\Lambda$, in the affine chart $b_1=1$. The purple lines contain sides with additional perimeter points. The blue square and circle illustrate the cases of a point on only one line and an intersection of lines containing sides that do not share a vertex, respectively. The red circles identify the vertices common to two sides with additional perimeter points. These are absent for the SPP; for $\mathbb C^3/(\mathbb Z_2\times\mathbb Z_2)$ there are three such vertices, so $\nu=3$. The intersection of the parallel sides of the SPP lies on $b_1=0$ and is not shown in this affine chart.}
 \label{fig:appc-poles}
\end{figure}

Figure~\ref{fig:appc-poles} illustrates the geometries relevant to this analysis. The first two configurations occur in the SPP, while $\mathbb C^3/(\mathbb Z_2\times\mathbb Z_2)$ provides an example of a vertex shared by two sides containing additional perimeter points at each of its three vertices. We now show that each of these vertices gives a simple pole of the right-hand side of \eqref{dpa}.

Let $v_I$ be a vertex shared by two sides containing additional perimeter points. The other baryonic chemical potentials can be eliminated locally because their quadratic form is nondegenerate at $v_I$. We denote by $x$ and $y$ the ratios to $\sum_J\Delta_J$ of the two remaining baryonic chemical potentials, associated with the sides $(I-1,I)$ and $(I,I+1)$, respectively, in the basis used to obtain \eqref{eq:appc-side-charge}. The indices $I-1$ and $I+1$ refer to the neighboring vertices of the polygon, rather than to additional perimeter points. At fixed $b_1=1$, after extremizing with respect to the other baryonic chemical potentials at vanishing conjugate charges, \eqref{eq:appc-volume-ext} and \eqref{eq:appc-compress} give
\begin{equation}\label{eq:appc-vertex-local}
 \frac{\sum_{J,K,L}C_{JKL}\Delta_J\Delta_K\Delta_L}{6(\sum_J\Delta_J)^3}
 =\frac{\pi^3}{\operatorname{Vol}(Y_5)(b)}
 -\det(b,v_{I-1},v_I)x^2-\det(b,v_I,v_{I+1})y^2.
\end{equation}
Near $v_I$ the volume formula \eqref{eq:volMSY} gives
\begin{equation}\label{eq:appc-vertex-inverse-volume}
 \frac{\pi^3}{\operatorname{Vol}(Y_5)(b)}
 \sim\frac{\det(b,v_{I-1},v_I)\det(b,v_I,v_{I+1})}
 {\det(v_{I-1},v_I,v_{I+1})}.
\end{equation}
The two vanishing determinants provide independent coordinates near $v_I$. At the limiting vertex, $x$ and $y$ must vanish by the two transverse derivatives of \eqref{eq:appc-vertex-local}. The equations extremizing \eqref{eq:appc-vertex-local} with respect to the determinants are nondegenerate at this point and can be solved locally. Substituting their stationary values gives, at leading order,
\begin{equation}\label{eq:appc-vertex-quartic}
 \frac{\sum_{J,K,L}C_{JKL}\Delta_J\Delta_K\Delta_L}{6(\sum_J\Delta_J)^3}
 \sim-\det(v_{I-1},v_I,v_{I+1})x^2y^2 .
\end{equation}
This calculation is particularly simple at the lower left vertex of the orbifold in Figure~\ref{fig:appc-poles}. The right-hand side of \eqref{eq:appc-vertex-local} becomes, at leading order, $b_2b_3-2b_2x^2-2b_3y^2$. Extremizing with respect to $b_2$ and $b_3$ gives $b_2=2y^2$ and $b_3=2x^2$, reproducing \eqref{eq:appc-vertex-quartic} with $\det(v_{I-1},v_I,v_{I+1})=4$.

The geometric origin of the quartic term in \eqref{eq:appc-vertex-quartic} can thus be traced back to the product of the two determinants vanishing at the same vertex in \eqref{eq:appc-vertex-inverse-volume}. More precisely, the stationary value is $x^2y^2$ times a nonvanishing analytic function, because it depends analytically on $x^2$ and $y^2$ and vanishes whenever either of them is zero. This also explains why no pole arises when only one incident side contains additional perimeter points: the stationary value then vanishes identically, and the corrections from the other directions are quadratic in $\omega_1\omega_2/(\sum_I\Delta_I)^2$.

The charges conjugate to the two remaining baryonic directions are $Q_{I-1,I}$ and $Q_{I,I+1}$, whose squares are given by \eqref{eq:appc-side-charge}. Their signs correspond to the choice of orientation of the two directions. At fixed $x$ and $y$, the stationary values of $\det(b,v_{I-1},v_I)$ and $\det(b,v_I,v_{I+1})$ are proportional to $y^2$ and $x^2$, respectively, with leading coefficient $\det(v_{I-1},v_I,v_{I+1})$. The electric charges correct these stationary values at order $\omega_1\omega_2/(\sum_J\Delta_J)^2$. In the equations for $x$ and $y$, these corrections are multiplied by $x$ and $y$, respectively, and are therefore subleading. Using \eqref{eq:appc-vertex-quartic} in \eqref{dpq}, we obtain
\begin{equation}\label{eq:appc-vertex-equations}
 \frac{xy^2}{Q_{I-1,I}}\sim\frac{x^2y}{Q_{I,I+1}}\sim
 \frac{\omega_1\omega_2}{N^2(\sum_J\Delta_J)^2\det(v_{I-1},v_I,v_{I+1})}.
\end{equation}
Hence $y/x$ approaches a finite nonzero value for generic charges, while $\omega_1\omega_2/(\sum_J\Delta_J)^2$ vanishes as $x^3$.

We contract \eqref{dpq} with the $\Delta_I$. From \eqref{eq:appc-vertex-quartic} and \eqref{eq:appc-vertex-equations} we obtain $\sum_Jh_J\Delta_J/\sum_J\Delta_J\sim 3Q_{I-1,I}x/2$. Its expansion about $v_I$ starts with $\Lambda+Q_I$ and receives the linear correction $Q_{I-1,I}x+Q_{I,I+1}y$. Comparing the two expressions and using \eqref{eq:appc-vertex-equations}, we find
\begin{equation}\label{eq:appc-pole-position}
 \Lambda+Q_I\sim-\frac12Q_{I-1,I}x .
\end{equation}
Substituting into the right-hand side of \eqref{dpa}, we obtain
\begin{equation}\label{eq:appc-pole-residue}
 \frac{(\sum_Jh_J\Delta_J)^2}{9\omega_1\omega_2}
 \sim-\frac{Q_{I-1,I}^{\,2}Q_{I,I+1}^{\,2}}
 {8N^2\det(v_{I-1},v_I,v_{I+1})(\Lambda+Q_I)}.
\end{equation}
Equation \eqref{eq:appc-pole-residue} determines the position and the residue of the simple pole at $\Lambda=-Q_I$. The determinant in the denominator is twice the area of the triangle formed by $w_{I-1},w_I,w_{I+1}$. For $\mathbb C^3/(\mathbb Z_2\times\mathbb Z_2)$ in Figure~\ref{fig:appc-poles} this determinant equals four at each vertex, giving a residue of $-Q_{I-1,I}^2Q_{I,I+1}^2/(32N^2)$.

The equations leading to \eqref{eq:appc-vertex-equations} uniquely determine the limiting values of $y/x$ and $\omega_1\omega_2/(N^2x^3(\sum_J\Delta_J)^2)$ for generic charges. Their nondegeneracy\footnote{Dividing the two equations leading to \eqref{eq:appc-vertex-equations} by $x^3$, we obtain equations analytic at $x=0$ in these two ratios. The determinant of their derivatives with respect to the ratios at $x=0$, with the equations normalized as in \eqref{eq:appc-vertex-equations} after multiplication by the corresponding charges and $\det(v_{I-1},v_I,v_{I+1})$, is $-Q_{I-1,I}\det(v_{I-1},v_I,v_{I+1})\neq0$. The implicit function theorem guarantees a unique local solution.} and \eqref{eq:appc-pole-position} guarantee that precisely one branch develops a simple pole at each vertex shared by two sides containing additional perimeter points. For $\mathbb C^3/(\mathbb Z_2\times\mathbb Z_2)$ the determinant in this test reduces to $-4Q_{I-1,I}$ at each vertex, confirming that the three vertices give three distinct simple poles for generic charges.

The $r$ factors obtained by subtracting the right-hand side of \eqref{dpa} from its left-hand side grow as $\Lambda^3$ for the $n$ values counted in \eqref{eq:appc-n} and as $\Lambda^2$ for the other values. When a value of the right-hand side grows as $\Lambda^2$, its leading coefficient is homogeneous of degree one in the electric charges, and thus differs generically from the unit coefficient of $\Lambda^2$ in $(J_1-\Lambda)(J_2-\Lambda)$. The product has $\nu$ simple poles at distinct finite values $\Lambda=-Q_I$, because the other factors are generically nonzero there. The product over the distinct values is the monic minimal polynomial of the right-hand side of \eqref{dpa}, evaluated at $(J_1-\Lambda)(J_2-\Lambda)$. The monic polynomial is obtained by dividing the primitive polynomial of appendix A by its leading coefficient. The coefficients of the primitive polynomial have no common factor, and the substitution $h_I=Q_I+\Lambda$ cannot create one at generic $Q_I$: it is an invertible linear change of variables upon adjoining $\Lambda$ to the coefficient ring. The leading coefficient thus clears precisely the $\nu$ simple poles, increasing the degree by $\nu$. We thus recover
\begin{equation}\label{eq:appc-final-degree}
 \deg_\Lambda\Phi=2r+n+\nu .
\end{equation}
For $dP_2$ we find $2\cdot11+8=30$. For the orbifold in Figure~\ref{fig:appc-poles} we have $r=5$, $n=1$ and $\nu=3$, giving degree 14. For the SPP and $L^{1,3,1}$, $r=4$, $n=2$ and $\nu=0$, giving degree ten in both examples. Substituting \eqref{eq:appc-r-general} and \eqref{eq:appc-n} into \eqref{eq:appc-final-degree} gives \eqref{eq:degree-general}.

\bibliographystyle{JHEP}
\bibliography{SE5_entropy}
\end{document}